\documentclass[10pt,logo,copyright]{nvidiatechreport}
\usepackage[authoryear,sort&compress,round]{natbib}
\usepackage{parskip}
\usepackage{subcaption}
\usepackage{float}
\usepackage{multirow}
\usepackage[breakable]{tcolorbox}
\usepackage[symbol]{footmisc}
\usepackage{courier}

\usepackage{arydshln}
\expandafter\let\csname endtabular*\endcsname\endtabular

\newcolumntype{M}[1]{>{\centering\arraybackslash}m{#1}}
\newcolumntype{L}[1]{>{\raggedright\arraybackslash}p{#1}}
\newcolumntype{Y}{>{\raggedright\arraybackslash}X}

\definecolor{BaseRow}{HTML}{F0F1F2}
\definecolor{OursRow}{HTML}{D9E8FC}

\newcommand{\rlAestheticsHeader}{\textbf{Audiobox Aesthetics} $\uparrow$ (1--10)}
\newcommand{\rlCmiHeader}{\textbf{CMI-RM} $\uparrow$ (1--5)}
\newcommand{\rlMuqHeader}{\textbf{MuQ} $\uparrow$}
\newcommand{\rlHumanEvalHeader}{\textbf{Human Evaluation} $\uparrow$ (1--5)}

\newlength{\rlAestheticsColWidth}
\newlength{\rlHumanEvalColWidth}
\newcommand{\rlTableSetup}[1][1.10]{%
  \small
  \setlength{\tabcolsep}{4pt}%
  \renewcommand{\arraystretch}{#1}%
  \settowidth{\rlAestheticsColWidth}{\rlAestheticsHeader}%
  \setlength{\rlAestheticsColWidth}{\dimexpr\rlAestheticsColWidth/2-\tabcolsep\relax}%
  \settowidth{\rlHumanEvalColWidth}{\rlHumanEvalHeader}%
  \setlength{\rlHumanEvalColWidth}{\dimexpr\rlHumanEvalColWidth/2-\tabcolsep\relax}%
}

\newcommand{\rlref}[1]{\textcolor{black!55}{#1}}
\newcommand{\rltarget}[1]{%
  #1\rlap{\kern0.08em\textsuperscript{$\dagger$}}%
}
\newcommand{\rlregress}[1]{%
  \textcolor{red!75!black}{%
    #1\rlap{\kern0.08em\textsuperscript{$\downarrow$}}%
  }%
}
\newcommand{\rltool}[1]{%
  #1\rlap{\kern0.08em\textsuperscript{$\diamondsuit$}}%
}

\tcbset{
  colback=gray!5!white,
  colframe=gray!60!black,
  boxrule=0.6pt,
  arc=3pt
}

\newtcolorbox{promptbox}[1][]{%
  title=#1,
  coltitle=black,
  fonttitle=\bfseries,
  colbacktitle=gray!15,
  breakable,
}

\title{Reinforcement Learning for Music Generation with Pairwise Reward Modeling}

\newcommand{\model}{\textit{DuetJudge}\xspace}

\DeclareRobustCommand{\tielabel}{%
  \texorpdfstring{\text{\normalfont\fontfamily{cmr}\scshape Tie}}{Tie}%
}

\author[1]{Zhisheng Zheng\footnote[2]{Work done during an internship at NVIDIA.}}
\author[2]{Zhifeng Kong}
\author[2]{Sang-gil Lee}
\author[2]{Mingbo Ma}
\author[2]{Jaehyeon Kim}
\author[2]{Arushi Goel}
\author[1]{David Harwath}
\author[2]{Mohammad Shoeybi}
\author[2]{Bryan Catanzaro}
\author[2]{Wei Ping\footnote[3]{Leads the effort. Correspondence to: <zszheng@utexas.edu>, <zkong, sanggill, wping@nvidia.com>.}}
\affil[1]{University of Texas at Austin}
\affil[2]{NVIDIA}

\hypersetup{
  colorlinks=true,
  citecolor=brown,
  urlcolor=gray,
  linkcolor=red,
}

\begin{abstract}
{\normalfont

Reinforcement learning for text-to-music generation requires rewards that reflect both alignment with the input text and perceptual quality. 
We introduce \model, an on-policy reward model that learns to directly compare two instrumental pieces conditioned on the same caption, without assigning independent scalar scores to each. 
Given a caption and two music clips, \model predicts A, B, or \tielabel. It prioritizes caption alignment and uses perceptual quality to distinguish similarly aligned candidates.
\model achieves 71\% agreement with human preferences on our test set, outperforming all evaluated score-based baselines. To use \model as a reward model in text-to-music RL, we ($i$) design a reward score based on aggregated pairwise preference probabilities, and ($ii$) introduce classifier-free guidance (CFG)-aware policy optimization for text-to-music models trained with CFG. 
We test \model using multiple in-distribution and out-of-distribution text-to-music models, and find systematic improvements in both automatic metrics and human ratings. 
Ablation studies further favor direct pairwise rewards over a Bradley--Terry scalar baseline under the same training settings. 
These results confirm the effectiveness of our proposed \model, our data curation and augmentation methods, our reward model training recipes and our text-to-music RL training recipes.
Our project page is available at \href{https://zhishengzheng.com/duetjudge}{\textcolor{brown}{DuetJudge-demo-site}}.

}
\end{abstract}

\begin{document}
\maketitle

\abscontent

\renewcommand{\thefootnote}{\arabic{footnote}}

\section{Introduction}

\begin{figure}[t!]
    \centering
    \includegraphics[width=\linewidth]{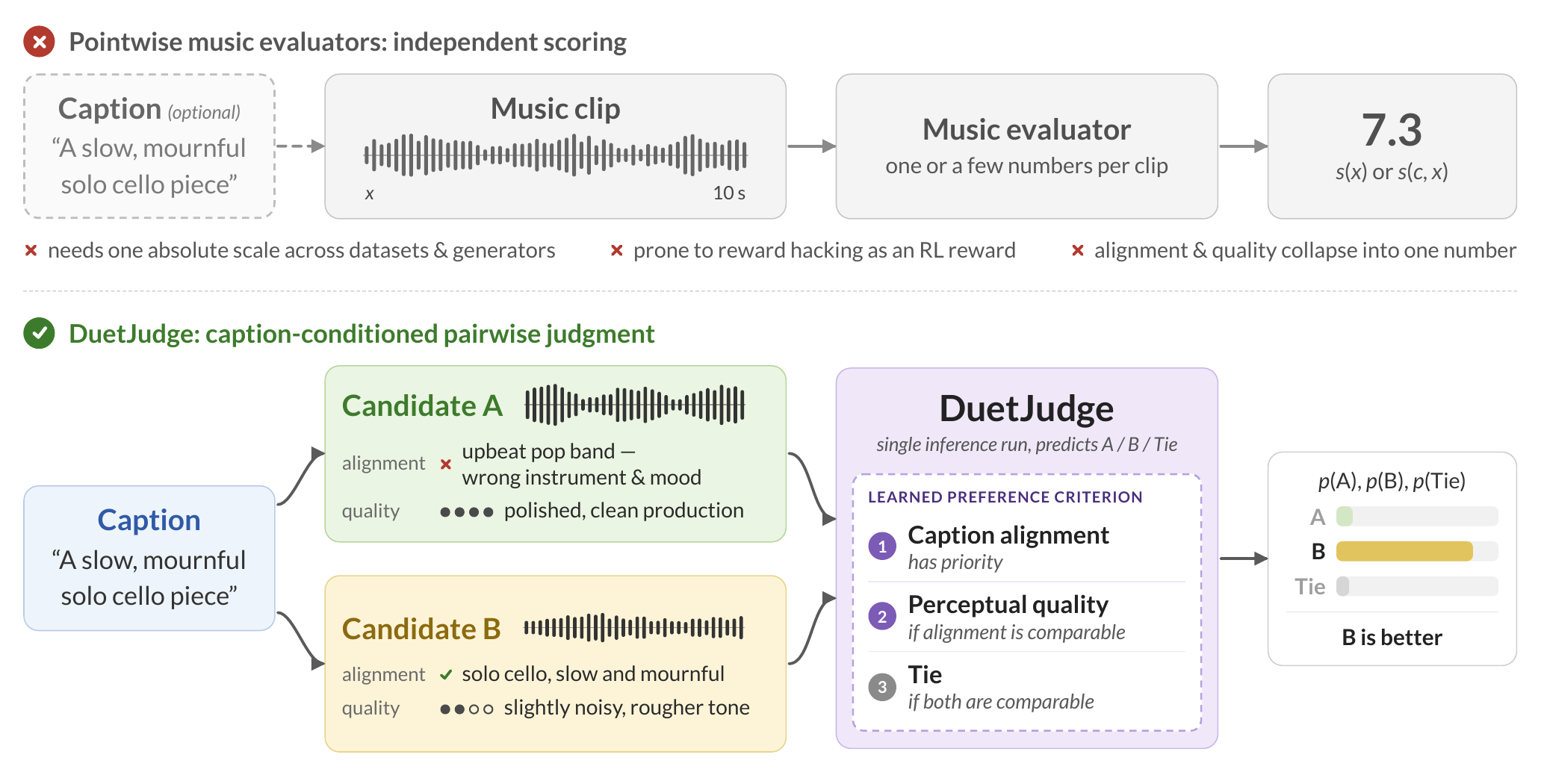}
    \caption{\textbf{From independent scoring to direct pairwise judgment.} Top: pointwise reward models evaluate each music clip independently. Bottom: \model{} jointly compares two candidates conditioned on the same caption, prioritizing caption alignment and then perceptual quality, with an explicit \tielabel{} option. Candidate B is preferred because it fulfills the requested instrument, tempo, and mood despite its less polished production.}
    \label{fig:model_overview}
\end{figure}

What makes music good? A compelling melody, an expressive performance, and clear production can all contribute, yet their importance depends on the music and the listener. Music-listening studies associate liking with situational appropriateness~\citep{north1996responses} and the attainment of listening goals~\citep{schafer2016goals}. For text-to-music generation, we focus on a concrete requirement: the music should fulfill the user's request. A polished, upbeat pop arrangement is not a successful response to a request for ``a slow, mournful solo cello piece'' (Figure~\ref{fig:model_overview}). Conversely, matching the requested instrument and mood does not make audible artifacts irrelevant. A useful judge must therefore consider both whether the music fulfills the request and whether it sounds good.

Existing pointwise music evaluators provide useful signals for these judgments. MuQ-MuLan~\citep{zhu2025muq} measures music--text similarity, while Audiobox Aesthetics~\citep{tjandra2025meta} predicts audio-only aesthetic scores. CMI-RM~\citep{ma2026cmi} estimates musicality and alignment separately, and TuneJury~\citep{kim2026tunejury} predicts an overall preference score. Although the latter two use \emph{pairwise supervision}, each scores a candidate without observing its alternative; pairwise training labels do not imply \emph{joint comparison} at inference. A direct judge can instead inspect both clips to determine which audible differences matter under the caption. We investigate whether learning the comparison itself can provide better music judgments and more effective rewards for generation.

However, jointly comparing two clips is not sufficient unless the preference criterion is explicit. How preferences are elicited can affect the judgments people make~\citep{slovic1995construction}. In text-to-music generation, overall listening appeal need not coincide with how well a clip matches its caption. MusicRL~\citep{cideron2024musicrl} reports that removing text tokens during preference reward-model training leaves prediction accuracy largely unchanged, suggesting that text adherence was not a primary driver of preference in its user-feedback setting. To prioritize \emph{request fulfillment}, we adopt a task-specific \emph{alignment-first, quality-second} criterion: a meaningful advantage in caption alignment takes precedence, while perceptual quality distinguishes comparably aligned candidates. This makes the intended priority explicit in the supervision rather than assuming it will emerge from unconstrained overall preferences.

We introduce \textbf{\model{}}, a caption-conditioned, pairwise, and on-policy reward model for instrumental pieces based on Audex~\citep{kong2026unified}. Given a caption and two clips (\emph{A}, \emph{B}), it jointly evaluates the candidates and predicts \emph{A} wins, \emph{B} wins, or a \tielabel{}, allowing a tie when neither candidate is meaningfully preferable or the audible evidence is insufficient.

We construct three complementary supervision families to train \textbf{\model{}}. (1) \emph{Holistic Preference} comparisons cover real and generated candidates whose musical content and perceptual quality may differ simultaneously. (2) \emph{Fine-grained Alignment} comparisons target individual musical attributes specified in the caption, including \emph{tempo, instrument, key, chord progression, genre, and mood}. (3) \emph{Perceptual Quality} comparisons vary the degradation applied to the same source clip, isolating quality differences while retaining the underlying musical content. We first train the model on music-understanding tasks, then fine-tune it on these comparisons to predict A, B, or \tielabel{}. Training includes \tielabel-labeled examples and presents each pair in both orders.

Evaluated as a standalone judge, \model{} achieves 71\% agreement with human preferences, outperforming all evaluated baselines. Beyond standalone evaluation, we assess its usefulness as a frozen reward model for reinforcement learning (RL). We use the on-policy \model{} to optimize music generation of Audex-2B and Audex-30B-A3B~\citep{kong2026unified}, and further use the same model as an off-policy reward model for an unseen diffusion-based generator~\citep{lee2025etta}. Across all three generators, optimization with the same frozen judge improves over the corresponding initialization on both automatic and human ratings. For Audex-2B, direct pairwise rewards also outperform a Bradley--Terry scalar reward-model baseline when both are optimized under the same optimization setup.

Our contributions are summarized below:
\begin{itemize}[
    leftmargin=1.3em,
    labelsep=0.45em,
    topsep=2pt,
    itemsep=2pt,
    parsep=0pt,
    partopsep=0pt
]
    \item \textbf{Direct pairwise music reward modeling.}
    We introduce \model{}, a caption-conditioned judge for instrumental music that jointly compares two candidates rather than scoring them independently. It predicts  a preference for \emph{A} or \emph{B}, or a \tielabel{} under an explicit \emph{alignment-first, quality-second} criterion. As a standalone judge, it achieves 71\% agreement with human preferences, outperforming all evaluated baselines.

    \item \textbf{Large-scale judgment data.}
    We construct 287K comparisons spanning holistic preferences, fine-grained alignment, and controlled quality degradations, with explicit tie supervision.

    \item \textbf{Effective rewards across scales and generators.}
    Using \model{} as a frozen RL judge improves Audex-2B and Audex-30B-A3B on all automatic metrics and human ratings. We introduce classifier-free guidance (CFG)-aware policy optimization, coupling direct guided-policy updates with unconditional-branch regularization.

    \item \textbf{Generalization to unseen generators.}
    We verify that the trained \model{} model can improve the quality of an unseen, diffusion-based generator without training on its outputs. The results indicate that \model{} can generalize across different models and generative modeling methods. 

    \item \textbf{Practical recipes for music reward modeling and RL.}
    Our ablations show that how music preferences are represented matters for downstream optimization: direct comparisons outperform independent scalar scoring, while retaining ties improves musicality and caption alignment. Comparisons among a policy's own same-caption generations also provide effective rewards without real-audio references.

\end{itemize}

\section{Judgment Data}
\label{sec:judgement_data}

\begin{figure}[htb]
    \centering
    \includegraphics[width=1\linewidth, trim=0 0 0 1.4cm, clip]{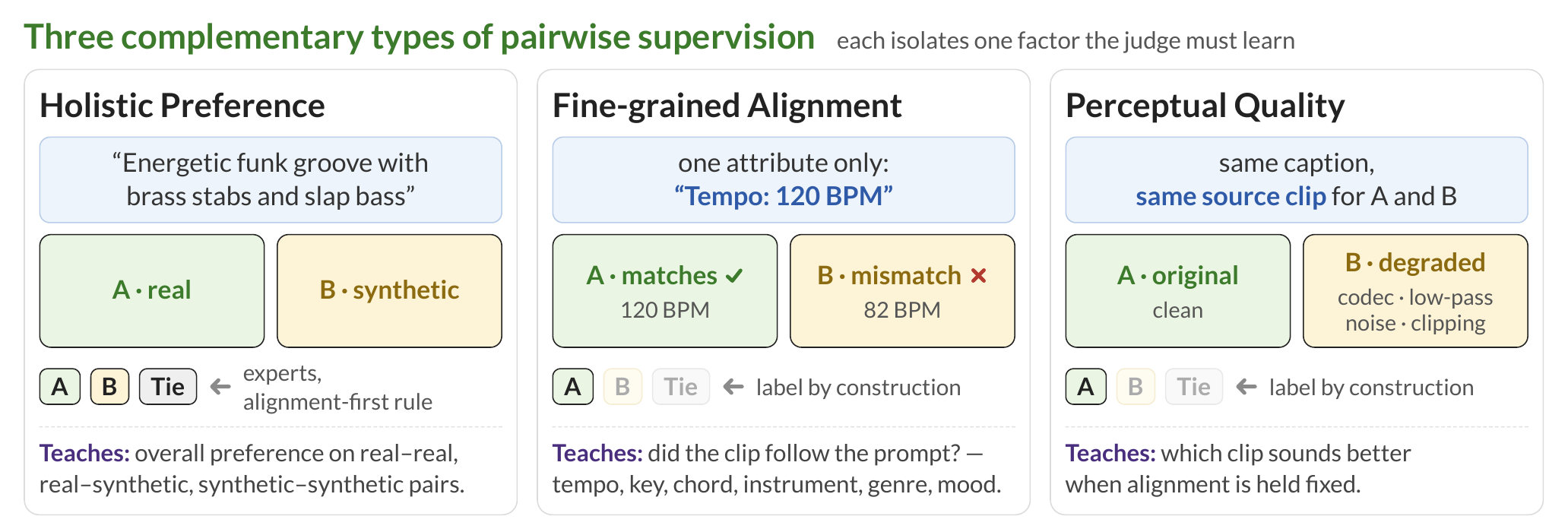}
    \caption{Three complementary forms of judgment supervision. Holistic pairs teach the full preference hierarchy; fine-grained pairs target captioned attributes; quality pairs target music quality under matched alignment.}
    \label{fig:judgment_data_overview}
\end{figure}

We construct judgment data under the \emph{request-fulfillment} criterion introduced above. Each example is a caption-conditioned comparison
\begin{equation*}
(c, x_A, x_B, y), \qquad y \in \{\mathrm{A}, \mathrm{B}, \tielabel{}\},
\end{equation*}
where $c$ is a caption, $x_A$ and $x_B$ are 10-second music clips, and $y$ identifies the preferred candidate in the presented order or a tie. We follow an \emph{alignment-first, quality-second} rule: a meaningful advantage in caption alignment determines the winner, while perceptual quality distinguishes comparably aligned candidates. We assign $\tielabel{}$ when the candidates are comparable in both alignment and quality, or when the audible evidence is insufficient.
Figure~\ref{fig:judgment_data_overview} illustrates the three supervision families, whose construction counts appear in Table~\ref{tab:judgment_data_main_summary}.

\subsection{Holistic Preference}
\label{sec:holistic_preference}
Holistic comparisons pair clips that may differ in both musical content and perceptual quality.
We first use non-vocal samples from academic sources and Audex models \citep{kong2026unified} to construct \emph{real--real}, \emph{real--synthetic}, and \emph{synthetic--synthetic} pairs, including comparisons across generators and between independent samples from the same generator.
We then use MuQ-MuLan~\citep{zhu2025muq} and Audiobox-PQ~\citep{tjandra2025meta} for preliminary candidate screening, followed by expert labeling of the preference decisions. 
Candidate positions are randomized, and reversed comparisons exchange A/B labels while preserving $\tielabel{}$. We refer to Appendix~\ref{app:holistic_preference} for more details.

\subsection{Fine-grained Alignment}
\label{sec:fine_grained_alignment}

Fine-grained comparisons test whether a clip matches a specific captioned attribute: \emph{tempo, instrument, key, chord progression, genre, or mood}. We construct these pairs from annotated real recordings, using the reference annotations to determine whether each clip matches the caption. For non-tie pairs, only one candidate matches the specified attribute. Where ties are included, both candidates match and have similar Audiobox-PQ scores. Auxiliary models check that the annotations remain valid for the selected clips, while attribute-specific checks remove ambiguous negatives. The clips need not match in other musical properties. These examples train the judge to prioritize the captioned attribute over differences in perceptual quality. Appendix~\ref{app:fine_grained_alignment} describes the verification and pair-construction procedures.

\subsection{Perceptual Quality}
\label{sec:perceptual_quality}

To focus on perceptual quality rather than differences in musical content, we compare versions of the same clip under a shared caption. Following prior work on evaluating audio metrics with controlled degradations~\citep{kilgour2018fr, huang2025aligning}, we create degraded versions of real recordings and generated clips using operations such as noise addition, low-pass filtering, and lossy compression. We either pair a source clip with a degraded version or compare two versions with different levels of the same degradation. We label the version with no added degradation or lower severity as preferred. These comparisons have no tie labels, and severity is compared only within each degradation type. For generated sources, both candidates come from the same model output, so the comparison concerns added degradation rather than whether the audio is real or generated. Appendix~\ref{app:perceptual_quality} details source screening, shared preprocessing, degradation settings, and severity sampling.

\begin{table}[htbp]
\centering
\caption{Overview of the judgment dataset.}
\label{tab:judgment_data_main_summary}
\small
\setlength{\tabcolsep}{3pt}
\renewcommand{\arraystretch}{1.0}
\begin{tabular}{@{}llrrr@{}}
\toprule
\textbf{Data family} & \textbf{Label source} & \textbf{\# Samples} & \textbf{Audio hours} & \textbf{Audio tokens} \\
\midrule
Holistic Preference & Expert labels & 163,327 & 908 & 82 M \\
Fine-grained Alignment & Controlled comparisons & 65,152 & 362 & 33 M \\
Perceptual Quality & Same-source degradation ordering & 59,239 & 329 & 30 M \\
\midrule
\textbf{Total} & & 287,718 & 1,599 & 145 M \\
\bottomrule
\end{tabular}
\end{table}

\section{Reward Modeling: \model}

Given a caption $c$ and an ordered pair of music clips $(x_A, x_B)$, \model jointly evaluates the two candidates under the alignment-first, quality-second criterion and generates a decision $y \in \{\mathrm{A}, \mathrm{B}, \tielabel{}\}$. Let $\phi$ denote the judge parameters and $y_{1:T_y}$ the token sequence representing the decision. We optimize a decision-only autoregressive objective:
\begin{equation}
\mathcal{L}_{\mathrm{judge}}(\phi)
=
-\sum_{t=1}^{T_y}
\log p_\phi(y_t \mid c, x_A, x_B, y_{<t}).
\end{equation}
Only tokens corresponding to the final decision contribute to the loss. Unlike pointwise reward models that assign an independent scalar score to each clip, \model directly learns a caption-conditioned comparison rule over the two candidates.

\subsection{Two-Stage Training}

We train \model{} in two stages, starting from Audex-2B~\citep{kong2026unified}. Stage~I strengthens music understanding through supervised fine-tuning on music, audio, and text instruction data. Stage~II specializes this checkpoint on the three comparison families in Section~\ref{sec:judgement_data}, using decision-only supervision to learn the alignment-first, quality-second preference rule.

In Stage II, we emphasize comparisons between generated clips with the same caption and fine-grained alignment examples, rather than sampling in proportion to dataset size. We give lower weight to quality-only examples so that easily detected audio artifacts do not outweigh differences in caption alignment. We include \tielabel-labeled pairs, present each comparison in both orders, and mix in audio-understanding and instruction data to help retain the model's existing capabilities. Appendices~\ref{app:judge_training} and~\ref{app:judge_training_config} provide the data mixture and training settings.

\subsection{Evaluating \model{} as a Music Judge}
\label{sec:judge_evaluation}
To assess whether \model has learned the intended alignment-first, quality-second criterion, we evaluate it as a standalone music judge on three complementary tests: human-labeled overall preference, alignment--quality conflicts, and same-source quality degradations.

\paragraph{Music evaluators.}
We compare against six existing pointwise baselines: Audiobox Aesthetics~\citep{tjandra2025meta} (CE and PQ) for audio-only aesthetics; CMI-RM~\citep{ma2026cmi} (Musicality and Alignment) for musicality and caption alignment; MuQ-MuLan~\citep{zhu2025muq} for music--text similarity; and TuneJury~\citep{kim2026tunejury} for overall preference. We additionally evaluate \model{}-BTRM, a pointwise reward model trained on the non-tie pairs from our judgment dataset using the Bradley--Terry objective~\citep{bradley1952rank}. It independently assigns a scalar score to each caption--music pair. Appendix~\ref{app:music_evaluators} provides further details on these evaluators and their scoring dimensions.

\paragraph{Pairwise decisions.}
Each pointwise baseline, including \model{}-BTRM, independently assigns scalar scores $s_A$ and $s_B$ to the two candidates, using the caption when supported. We predict \tielabel{} if $|s_A-s_B|<\delta$, with the threshold $\delta$ optimized separately for each baseline; otherwise, the higher-scoring candidate wins.

For \model{}, we average decision probabilities over both candidate orders after aligning the \emph{A}/\emph{B} labels. We predict \tielabel{} if $|P(\mathrm{A})-P(\mathrm{B})|<0.05$ or $P(\tielabel{})>0.25$ (thresholds tuned on a held-out development set); otherwise, the higher-probability candidate wins. These thresholds are used only for judge evaluation; the default RL reward uses probabilities directly.

\begin{figure*}[htb]
    \centering

    \begin{minipage}[c]{0.45\textwidth}
        \centering
        \small
        \setlength{\tabcolsep}{3pt}
        \renewcommand{\arraystretch}{1.3}

        \begin{tabularx}{\linewidth}{
            @{}l*{3}{>{\centering\arraybackslash}X}@{}
        }
        \toprule
        \textbf{Judge}
        & \textbf{Overall}
        & \textbf{Tie}
        & \textbf{Non-tie} \\
        \midrule
        Audiobox-CE       & 42.0 & 25.0 & 46.3 \\
        Audiobox-PQ       & 46.0 & 25.0 & 51.2 \\
        CMI-RM Musicality & 42.0 & 20.0 & 47.5 \\
        CMI-RM Alignment  & 41.0 & 25.0 & 45.0 \\
        MuQ-MuLan         & 54.0 & 50.0 & 55.0 \\
        TuneJury          & 53.0 & 30.0 & 58.8 \\
        \midrule
        \model{}-BTRM & 63.0 & 50.0 & 66.3 \\
        \rowcolor{OursRow}
        \textbf{\model{} (ours)}
        & \textbf{71.0}
        & \textbf{60.0}
        & \textbf{73.8} \\
        \bottomrule
        \end{tabularx}
    \end{minipage}
    \hfill
    \begin{minipage}[c]{0.54\textwidth}
        \centering
        \includegraphics[
            width=\linewidth
        ]{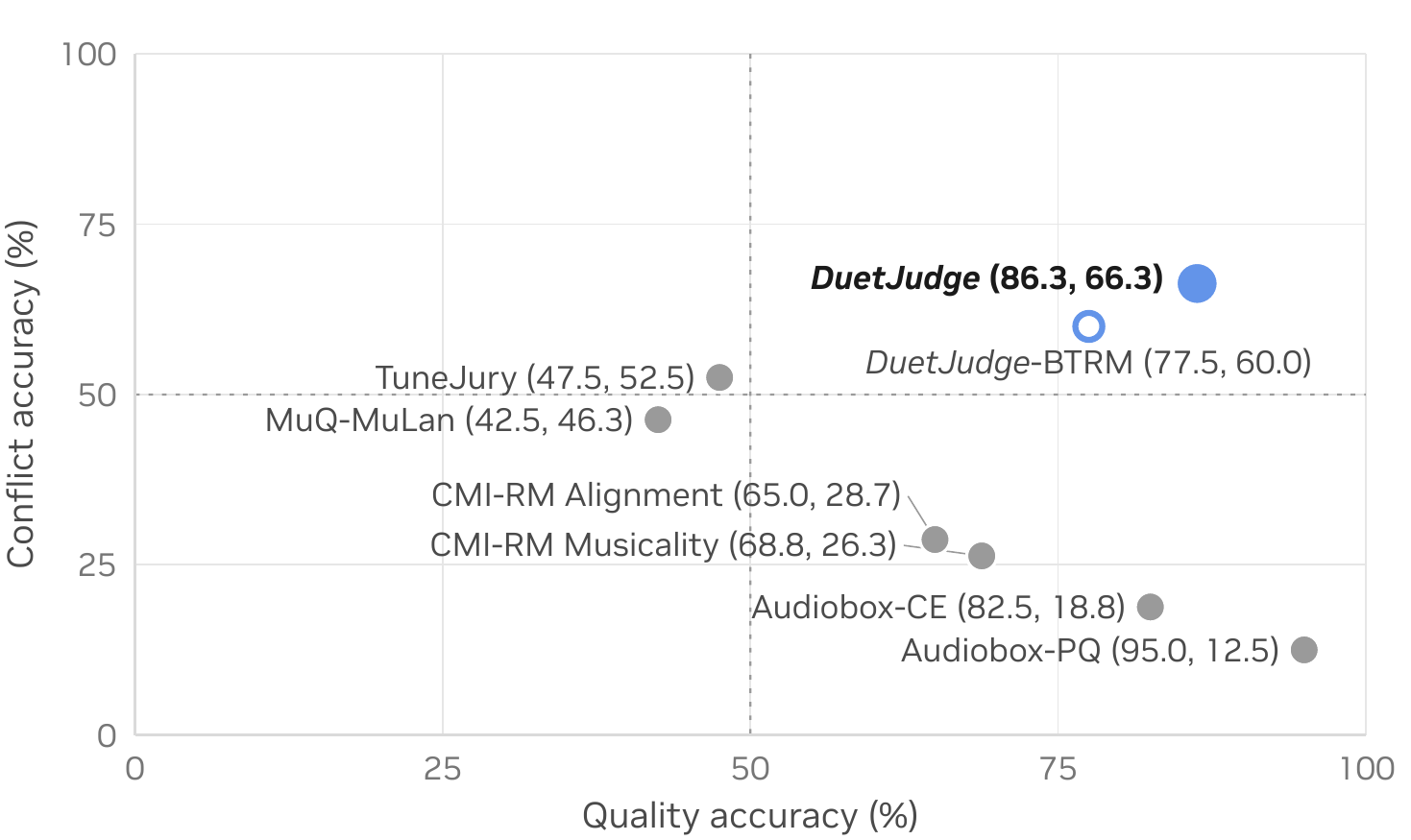}
    \end{minipage}

    \vspace{-2mm}
    \caption{
        \textbf{Music-judge evaluation.} All scores are percentages ($\uparrow$). \model{}-BTRM denotes the pointwise Bradley--Terry reward-model baseline.
        \textbf{Left:} Exact-label accuracy overall and on human-labeled Tie and non-Tie subsets; these are accuracies, not predicted Tie rates.
        \textbf{Right:} Judge accuracy on same-source quality degradations (x-axis) and alignment--quality conflicts (y-axis), evaluated against construction-derived reference labels.
    }
    \label{fig:judge_human_agreement}
\end{figure*}

\paragraph{Overall preference.}
We evaluate agreement with human preferences on same-caption pairs of Audex-2B outputs. We sample a subset of captions from the Song Describer Dataset~\citep{manco2023thesong} and generate two music candidates for each caption using different random seeds. Human listeners compare these pairs and assign a preference label in $\{\mathrm{A},\mathrm{B},\tielabel{}\}$ following the alignment-first, quality-second protocol in Appendix~\ref{app:overall_preference_annotation}. This tests whether the judge can distinguish between outputs of the base model used for Audex-2B RL. We retain only pairs with unanimous human labels and report decision accuracy overall and separately for human-labeled tie and non-tie pairs. As shown in Figure~\ref{fig:judge_human_agreement}, \model achieves 71.0\% overall accuracy, exceeding \model{}-BTRM (63.0\%) and the strongest existing evaluator, MuQ-MuLan (54.0\%). It also outperforms \model{}-BTRM on both the tie subset (60.0\% vs. 50.0\%) and the non-tie subset (73.8\% vs. 66.3\%), achieving the highest accuracy in all three settings.

\paragraph{Alignment--quality conflicts.}
We construct conflict pairs only from non-tied overall-preference examples whose preferred candidate was selected at the caption-alignment stage of human annotation, excluding cases decided by the quality tiebreaker. We degrade the perceptual quality of this better-aligned candidate and compare it with the unmodified alternative, retaining the degraded candidate as the construction-based reference choice. Figure~\ref{fig:judge_human_agreement} shows that \model{} achieves the highest accuracy of 66.3\%, exceeding the strongest baseline, \model{}-BTRM (60.0\%), by 6.3 percentage points. TuneJury achieves 52.5\%, while Audiobox-CE and Audiobox-PQ obtain only 18.8\% and 12.5\%, respectively. The latter two use audio-only scores that reflect listening quality but do not account for caption alignment.

\paragraph{Perceptual quality.}
We construct same-source quality pairs by comparing the same degraded winners with their original versions, using the originals as the reference choices. \model{} achieves 86.3\% accuracy, exceeding \model{}-BTRM (77.5\%) and ranking second overall behind Audiobox-PQ (95.0\%). MuQ-MuLan and TuneJury obtain only 42.5\% and 47.5\%, respectively, showing limited ability to distinguish the originals from their degraded versions. Together, these results suggest that \model{}'s stronger performance on alignment--quality conflicts is not simply due to ignoring quality: it recognizes perceptual defects while giving caption alignment priority.

\section{Policy Optimization}
\label{sec:policy_optimization}

Having trained \model to make alignment-first, quality-second comparisons, we next test whether optimizing against its judgments improves text-to-music generation. We keep the judge fixed and aggregate its pairwise preference probabilities among candidates for the same caption into relative rewards. We first optimize autoregressive Audex with a CFG-aware RL algorithm that uses the guided policy consistently for rollout generation and likelihood evaluation, while separately regularizing the unconditional branch. We then apply the same frozen judge to an out-of-domain generator, whose outputs are absent from \model's training data, to further assess reward transfer to an unseen generator with a different architecture (see Section \ref{sec:policy_optimization_diffusion}).

\paragraph{Pairwise reward construction.}
For each caption $c$, we sample $G$ candidate audio clips $x_1,\ldots,x_G$ and compare every pair in both presentation orders using the frozen \model. For notational simplicity, we omit the caption index $c$ when referring to candidates within the same group, writing $x_i$ and $r_i$ in place of $x_{c,i}$ and $r_{c,i}$.

Here, $i$ and $j$ identify candidates within the group, whereas A and B denote their presentation slots in a particular comparison. For the ordered pair $(x_i,x_j)$, the judge input is instantiated as $(x_A,x_B)=(x_i,x_j)$. Let $q_\phi(y\mid c,x_i,x_j)$ denote the judge's decision-probability estimates, normalized over $y\in\{\text{A},\text{B},\tielabel{}\}$. Appendix~\ref{app:shared_reward} describes probability extraction. We average the probability of preferring candidate $i$ over candidate $j$ across the two presentation orders:
\[
p_{ij}
=
\frac{1}{2}
\left[
q_\phi(\mathrm{A} \mid c,x_i,x_j)
+
q_\phi(\mathrm{B} \mid c,x_j,x_i)
\right].
\]
The first term presents $x_i$ as A, while the second presents it as B; both therefore express a preference for the same candidate $x_i$. Each candidate clip receives one reward by averaging preference margins over other candidates:
\begin{equation}
\label{eq:policy_candidate_reward}
r_i
=
\frac{1}{|\mathcal{N}_i|}
\sum_{j \in \mathcal{N}_i}
\left(p_{ij}-p_{ji}\right),
\end{equation}

where $\mathcal N_i$ contains opponents with retained comparison outcomes and $|\mathcal N_i|>0$. Comparisons without usable outcomes are excluded.

For fixed opponents, Equation~\ref{eq:policy_candidate_reward} is linear in the judge’s probabilities: $p_{ij}-p_{ji}$ is the model-estimated expected outcome under win, tie, and loss utilities of $+1$, $0$, and $-1$, respectively. \tielabel{} probability remains in the three-way normalization rather than being redistributed to A and B. Using probabilities instead of hard decisions retains weak preference signals that would otherwise be discarded. The resulting reward lies in $[-1,1]$ and measures relative preference within a caption group, not absolute quality. The same construction applies to both generator families because it depends only on the caption and rendered audio.

\subsection{Reward-Guided Optimization}
\label{sec:autoregressive}

We optimize Audex-2B and Audex-30B-A3B, autoregressive text-to-music models that represent music as interleaved XCodec1 tokens~\citep{ye2025codec}. For each caption $c$, candidate $i$ is generated as a codec-token sequence $\mathbf a_{c,i}$, decoded to audio $x_{c,i}$, and assigned the reward $r_{c,i}$ from Equation~\eqref{eq:policy_candidate_reward}. Let $\theta$ denote the trainable generator parameters.

\paragraph{CFG-aware policy.}
Classifier-free guidance (CFG) combines conditional and unconditional predictions to strengthen conditioning without a separate classifier. Originally introduced for diffusion models~\citep{ho2022classifier}, it also applies to autoregressive next-token logits~\citep{sanchez2024stay}. Following Audex~\citep{kong2026unified}, we define the guided audio-token policy as
\begin{equation}
    \pi_\theta^{\mathrm{cfg}}(\cdot \mid c,\mathbf a_{<t})
    =
    \operatorname{softmax}
    \left(
        \frac{
            \gamma \mathbf z_{\theta,t}^{c}
            +
            (1-\gamma)\mathbf z_{\theta,t}^{\emptyset}
        }{\tau}
    \right).
    \label{eq:ar_cfg_policy}
\end{equation}
Here, $\mathbf z_{\theta,t}^{c}$ and $\mathbf z_{\theta,t}^{\emptyset}$ are logits for caption $c$ and its length-matched null prompt $\emptyset$, evaluated on the same generated prefix. The guidance scale $\gamma$ controls conditioning strength: $\gamma=1$ recovers conditional sampling, while $\gamma>1$ amplifies the conditional--unconditional logit difference. The parameter $\tau>0$ is the standard language-model sampling temperature. Using conditional-only likelihoods for guided rollouts would introduce a distribution mismatch. We therefore use Equation~\eqref{eq:ar_cfg_policy} consistently for rollout generation and current-, old-, and reference-policy likelihoods, with the same $\gamma$, $\tau$.

\paragraph{Sequence-level optimization.}
We optimize the guided policy with GSPO~\citep{zheng2025gspo}, using within-caption standardized rewards as sequence-level advantages. Its loss, $\mathcal L_{\mathrm{GSPO}}$, applies clipping to length-normalized sequence likelihood ratios. Null logits are computed from the current model but detached for GSPO, preserving guided probabilities while routing reward gradients through the conditional computation. We take one optimizer step per rollout batch; Appendix~\ref{app:ar_policy_update} details advantage normalization, the objective, and gradient paths.

\paragraph{Guided and null-policy regularization.}
Because the conditional and null computations share parameters, stopping GSPO gradients through the null branch does not freeze it. We therefore anchor the guided and null policies to a frozen supervised fine-tuning (SFT) reference: $\mathcal L_{\mathrm{reg}}^{\mathrm{cfg}}$ constrains the guided sampling distribution, while $\mathcal L_{\mathrm{reg}}^{\emptyset}$ constrains the unconditional baseline used by CFG. The total objective is
\begin{equation}
    \mathcal L(\theta) = \mathcal L_{\mathrm{GSPO}}(\theta) + \lambda_{\mathrm{cfg}}\mathcal L_{\mathrm{reg}}^{\mathrm{cfg}}(\theta) + \lambda_\emptyset\mathcal L_{\mathrm{reg}}^{\emptyset}(\theta),
    \label{eq:ar_total_loss}
\end{equation}
with $\lambda_{\mathrm{cfg}}=0.005$ and $\lambda_\emptyset=0.1$ unless otherwise stated. Both regularizers are sampled, KL-inspired penalties; the null regularizer back-propagates through the current null branch. Appendices~\ref{app:ar_regularization} and~\ref{app:ar_training_config} describe the penalties and training settings.

\paragraph{Computational cost.}
With $G=16$, pairwise judging accounts for at most 26.2\% of the total wall-clock training time for Audex-2B. This proportion further decreases when scaling the policy to 30B, as policy generation becomes more expensive while the judging workload remains unchanged. Thus, pairwise reward computation incurs a modest computational overhead, with policy generation remaining the primary runtime bottleneck.

\subsection{Main Results}
We evaluate reward-guided optimization on Audex-2B and Audex-30B-A3B using the non-vocal subset of the Song Describer Dataset~\citep{manco2023thesong}, following the same testset setup as~\citet{lee2025etta}. We use the music evaluators introduced in Section~\ref{sec:judge_evaluation} as separate reward baselines. Each evaluator independently scores every rollout, and we discretize its raw scalar score using metric-specific bins to obtain the training reward, without pairwise comparisons.

For automatic evaluation, we report five scores from these evaluators: Audiobox Aesthetics CE and PQ, CMI-RM Musicality and Alignment, and MuQ-MuLan score (denoted MuQ in tables). Table~\ref{tab:main_results} also reports mean overall quality (OVL, without captions) and caption relevance (REL, with captions) on a 1–5 scale. ``Reference Audio'' denotes the dataset recordings, while ``Base'' denotes each generator’s initialization without RL.

\begin{table*}[htb]
\centering
\caption{Reward-guided generation results for Audex-2B and Audex-30B-A3B. \textcolor{red!75!black}{$\downarrow$} marks scores below the Base; $\dagger$ marks the training-reward metric. \model improves all five automatic metrics and both human ratings over each generator’s initialization. 
}
\label{tab:main_results}

\rlTableSetup[1.08]

\resizebox{0.95\textwidth}{!}{%
\begin{tabular}{@{}l*{2}{M{\rlAestheticsColWidth}}ccc*{2}{M{\rlHumanEvalColWidth}}@{}}
\toprule
\multirow{2}{*}{\textbf{Training reward}}
& \multicolumn{2}{c}{\rlAestheticsHeader}
& \multicolumn{2}{c}{\rlCmiHeader}
& \multirow{2}{*}{\rlMuqHeader}
& \multicolumn{2}{c@{}}{\rlHumanEvalHeader}
\\
\cmidrule(lr){2-3}
\cmidrule(lr){4-5}
\cmidrule(lr){7-8}
& \textbf{CE} & \textbf{PQ} & \textbf{Musicality} & \textbf{Alignment} & & \textbf{OVL} & \textbf{REL} \\
\midrule

\rlref{Reference Audio} & \rlref{7.368} & \rlref{7.862} & \rlref{1.883} & \rlref{1.698} & \rlref{0.301} & \rlref{3.765} & \rlref{3.606} \\

\toprule
\addlinespace[4pt]
\multicolumn{8}{@{}c}{Base model: Audex-2B \citep{kong2026unified}} \\
\addlinespace[4pt]
\rowcolor{BaseRow}
Base (no RL) & 6.852 & 7.257 & 0.651 & 1.006 & 0.209 & 2.697 & 2.606 \\

Audiobox-CE & \rltarget{\textbf{8.137}} & 8.022 & 0.718 & 1.025 & \rlregress{0.142} & \rlregress{2.412} & \rlregress{2.206} \\

Audiobox-PQ & 7.944 & \rltarget{\textbf{8.478}} & 0.831 & 1.041 & \rlregress{0.151} & 2.912 & 2.697 \\

CMI-RM Musicality & 8.009 & 8.342 & \rltarget{\textbf{1.961}} & 1.643 & \rlregress{0.168} & \rlregress{2.636} & \rlregress{2.312} \\

CMI-RM Alignment & 7.697 & 7.782 & 1.900 & \rltarget{\textbf{2.067}} & \rlregress{0.076} & \rlregress{2.606} & 2.656 \\

MuQ-MuLan & 7.367 & 7.737 & 0.793 & 1.082 & \rltarget{0.264} & 2.697 & \textbf{3.030} \\

TuneJury & 7.994 & 8.205 & 1.283 & 1.200 & \rlregress{0.145} & 2.971 & 2.758 \\

\addlinespace[1pt]

\rowcolor{OursRow}
\textbf{\model{} (ours)} & 7.717 & 8.123 & 1.303 & 1.435 & \textbf{0.296} & \textbf{3.147} & 2.927 \\

\toprule
\addlinespace[4pt]
\multicolumn{8}{@{}c}{Base model: Audex-30B-A3B \citep{kong2026unified}} \\
\addlinespace[4pt]
\rowcolor{BaseRow}
Base (no RL) & 7.210 & 7.631 & 1.029 & 1.351 & 0.299 & 2.818 & 3.112 \\
\rowcolor{OursRow}
\textbf{\model{} (ours)} & \textbf{7.743} & \textbf{8.163} & \textbf{1.634} & \textbf{1.686} & \textbf{0.350} & \textbf{3.545} & \textbf{3.375} \\

\bottomrule
\end{tabular}
}
\end{table*}

\paragraph{Reward-guided optimization.}
\model{} is the only evaluated reward that improves all five automatic metrics and both human ratings over Audex-2B Base (Table~\ref{tab:main_results}). Human OVL and REL rise from 2.697 to 3.147 and from 2.606 to 2.927, respectively. Among the tested rewards, \model{} achieves the highest MuQ and OVL, while MuQ-MuLan attains the highest REL without improving OVL. In contrast, optimizing Audiobox-CE or CMI-RM Musicality lowers both human ratings despite gains in the corresponding automatic metric, and TuneJury improves human ratings but reduces MuQ. These comparisons support \model{} as a reward for jointly improving alignment and quality.

\paragraph{Reward optimization across model scales.}
The same frozen judge improves Audex-30B-A3B on all five automatic metrics and both human ratings. After RL, the 30B model also outperforms the optimized 2B model on every reported metric. Reward-guided optimization therefore complements model scaling, benefiting both the smaller generator and the stronger initialization.

\subsection{Ablation Studies}

We study how preference modeling, judge training, reward construction, and policy regularization affect downstream optimization of Audex-2B~\citep{kong2026unified}.

\subsubsection{Preference Modeling and Optimization}

Table~\ref{tab:audex_optimization_rm_ablation} compares DPO with GSPO using either \model{}-BTRM or \model{} as the reward model. \model{}-BTRM scores candidates independently and is trained with the Bradley--Terry objective~\citep{bradley1952rank}, whereas \model{} compares candidates directly. We use the same non-tie judgment pairs for DPO training and for training both reward models. DPO trains the generator directly on these pairs; GSPO instead uses rewards from the trained reward model to optimize the generator.

With both reward models trained on the same non-tie pairs, GSPO with \model{} outperforms GSPO with \model{}-BTRM on all five automatic metrics, increasing CMI-RM Musicality from 0.998 to 1.133 and Alignment from 1.229 to 1.315. DPO also improves all five metrics over Base, with higher alignment scores but lower quality scores than either of these GSPO variants. Adding tie-labeled pairs to the same training set for \model{} further increases CMI-RM Musicality and Alignment to 1.303 and 1.435, respectively, with a small decrease in Audiobox-CE. These results favor direct pairwise rewards over pointwise rewards when both reward models are trained on the same non-tie data, with further gains from including ties in \model{} training.

\begin{table*}[htb]
\centering
\caption{Comparison of DPO and GSPO with pointwise or pairwise rewards on Audex-2B. DPO and the two non-tie GSPO variants use the same judgment pairs. The final variant adds tie-labeled pairs when training DuetJudge.}
\label{tab:audex_optimization_rm_ablation}

\rlTableSetup
\resizebox{0.9\textwidth}{!}{%
\begin{tabular}{@{}llc*{2}{M{\rlAestheticsColWidth}}ccc@{}}
\toprule
\multirow{2}{*}{\textbf{Optimization}}
& \multirow{2}{*}{\textbf{Reward model}}
& \multirow{2}{*}{\textbf{Judgment data}}
& \multicolumn{2}{c}{\rlAestheticsHeader}
& \multicolumn{2}{c}{\rlCmiHeader}
& \multirow{2}{*}{\rlMuqHeader} \\
\cmidrule(lr){4-5}\cmidrule(lr){6-7}
& & & \textbf{CE} & \textbf{PQ}
& \textbf{Musicality} & \textbf{Alignment} & \\
\midrule

\rowcolor{BaseRow}
Base (no RL) & -- & --
& 6.852 & 7.257 & 0.651 & 1.006 & 0.209 \\

\midrule

DPO & --
& \multirow{3}{*}{Non-Tie}
& 7.292 & 7.701 & 0.987 & 1.325 & 0.288 \\

GSPO & \model{}-BTRM &
& 7.698 & 8.035 & 0.998 & 1.229 & 0.269 \\

GSPO & \model{} &
& \textbf{7.771} & 8.119 & 1.133 & 1.315 & 0.278 \\

\midrule

\rowcolor{OursRow}
GSPO & \model{} & Non-Tie + Tie
& 7.717 & \textbf{8.123} & \textbf{1.303}
& \textbf{1.435} & \textbf{0.296} \\

\bottomrule
\end{tabular}}
\end{table*}

\subsubsection{Judge Training and Reward Construction}

Table~\ref{tab:rl_core_ablation} examines how judge training and reward construction affect downstream Audex-2B optimization.

\begin{table*}[htb]
\centering
\caption{Ablations of the judgment data, judge training, reward computation, and comparison set for Audex-2B.}
\label{tab:rl_core_ablation}

\rlTableSetup
\resizebox{0.95\textwidth}{!}{%
\begin{tabular}{@{}l*{2}{M{\rlAestheticsColWidth}}ccc@{}}
\toprule
\multirow{2}{*}{\textbf{Configuration}}
& \multicolumn{2}{c}{\rlAestheticsHeader}
& \multicolumn{2}{c}{\rlCmiHeader}
& \multirow{2}{*}{\rlMuqHeader} \\
\cmidrule(lr){2-3}\cmidrule(lr){4-5}
& \textbf{CE} & \textbf{PQ}
& \textbf{Musicality} & \textbf{Alignment} & \\
\midrule

\rowcolor{OursRow}
Full recipe (default)
& 7.717 & \textbf{8.123}
& \textbf{1.303} & \textbf{1.435} & \textbf{0.296} \\

\midrule
\multicolumn{6}{@{}l}{\textit{\textbf{Judgment-data composition}}} \\
Holistic Preference only
& 7.553 & 7.930 & 0.941 & 1.329 & 0.269 \\
w/o Fine-grained Alignment
& 7.778 & 8.099 & 1.259 & 1.332 & 0.268 \\
w/o Perceptual Quality
& 7.516 & 7.953 & 1.074 & 1.392 & 0.280 \\

\midrule
\multicolumn{6}{@{}l}{\textit{\textbf{Judge-training changes}}} \\
w/o tie-labeled pairs
& 7.771 & 8.119 & 1.133 & 1.315 & 0.278 \\
w/o swap augmentation
& 7.670 & 8.019 & 1.054 & 1.252 & 0.289 \\

\midrule
\multicolumn{6}{@{}l}{\textit{\textbf{Reward-construction changes}}} \\
w/o order averaging
& 7.747 & 8.020 & 1.248 & 1.406 & 0.295 \\
Hard-decision rewards
& 7.588 & 7.939 & 1.165 & 1.368 & 0.283 \\

\midrule
\multicolumn{6}{@{}l}{\textit{\textbf{Joint changes}}} \\
w/o swap augmentation and order averaging
& 7.682 & 8.006 & 0.944 & 1.177 & 0.264 \\
w/o swap augmentation; hard-decision rewards
& \textbf{7.818} & 8.107 & 1.059 & 1.235 & 0.262 \\

\midrule
\multicolumn{6}{@{}l}{\textit{\textbf{Comparison-set changes}}} \\
Real-audio references only
& 7.504 & 7.753 & 1.107 & 1.345 & 0.293 \\
Intra-group + real-audio references
& 7.721 & 8.051 & 1.173 & 1.380 & 0.283 \\

\bottomrule
\end{tabular}}
\end{table*}

\paragraph{Tie supervision.}
Following prior work on tie-aware reward learning and LLM
alignment~\citep{liu2024rewardties,guo2025todo,chen2025dpoties},
we retain explicit \tielabel{} supervision for comparisons
without a meaningful preference.
Under the default reward construction, including tie-labeled
pairs raises CMI-RM Musicality from 1.133 to 1.303 and Alignment
from 1.315 to 1.435, with a small decrease in Audiobox-CE.

\paragraph{Swap augmentation and order averaging.}
Training-time swap augmentation adds label-consistent reversed
pairs, whereas reward-time order averaging combines both
presentation orders after aligning candidate identities.
With probability-margin rewards, swap augmentation improves
all five automatic metrics whether or not order averaging is used.
Order averaging further improves four of five metrics under
either training setting, with a small decrease in Audiobox-CE.
Its MuQ gain is larger without swap augmentation
(0.264 to 0.289) than with it (0.295 to 0.296).
These results favor using both rather than treating either
as a substitute for the other.

\paragraph{Probability margins versus hard decisions.}
With order averaging fixed, probability-margin rewards
(Equation~\eqref{eq:policy_candidate_reward}) outperform
hard-decision rewards on all five automatic metrics for
the swap-trained judge.
Without swap augmentation, however, margins improve CMI-RM
Alignment and MuQ but yield lower Audiobox scores and slightly
lower CMI-RM Musicality.
Thus, the advantage of probability margins depends on the
judge-training configuration in these experiments.

\paragraph{Comparison set.}
We compare intra-group opponents, real-audio references,
and their combination.
The references are source excerpts paired with noisy captions,
not guaranteed preferred targets.
Intra-group comparisons outperform reference-only comparisons
on all five automatic metrics.
Adding real references raises Audiobox-CE only from 7.717
to 7.721 while lowering the other four scores.
These results favor comparing the current policy's own
same-caption outputs: paired real recordings are not required
for effective reward construction in this setting.

\subsubsection{Group Size and Policy Regularization}
\label{app:group_regularization_ablation}

\begin{figure}[H]
    \centering
    \begin{subfigure}{0.32\linewidth}
        \centering
        \includegraphics[width=\linewidth]{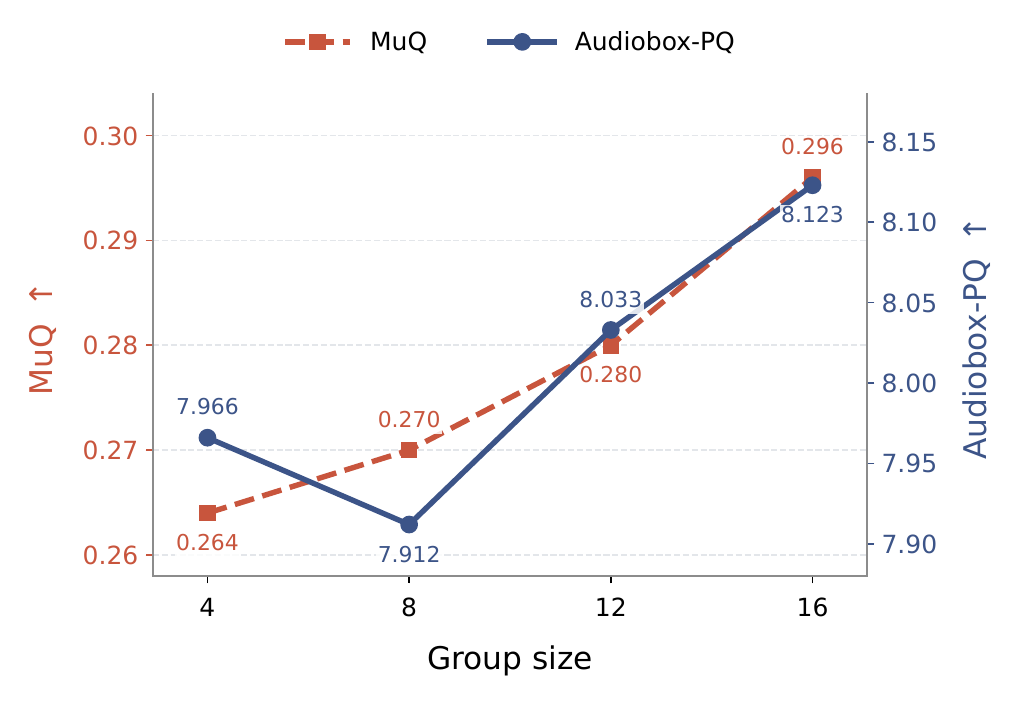}
        \caption{Rollout group size $G$.}
        \label{fig:ablation_group_size}
    \end{subfigure}
    \hfill
    \begin{subfigure}{0.32\linewidth}
        \centering
        \includegraphics[width=\linewidth]{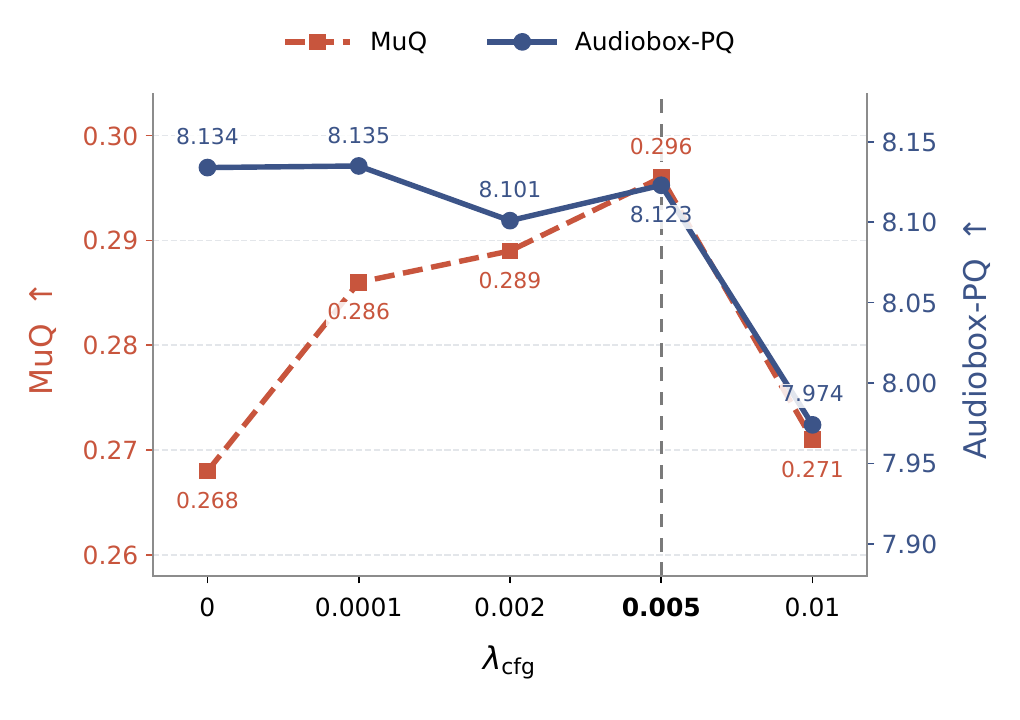}
        \caption{Guided regularization $\lambda_{\mathrm{cfg}}$.}
        \label{fig:ablation_reg_g}
    \end{subfigure}
    \hfill
    \begin{subfigure}{0.32\linewidth}
        \centering
        \includegraphics[width=\linewidth]{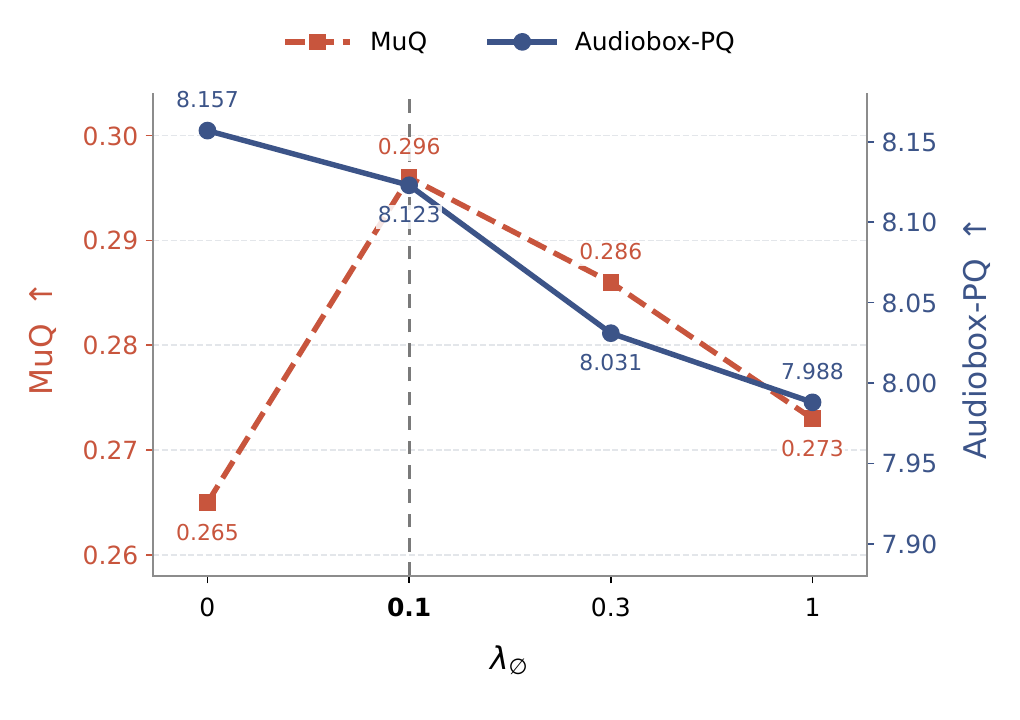}
        \caption{Null regularization $\lambda_\emptyset$.}
        \label{fig:ablation_reg_null}
    \end{subfigure}

    \caption{Sensitivity of Audex-2B RL to rollout group size and the regularization coefficients in Equation~\eqref{eq:ar_total_loss}. Curves report MuQ and Audiobox-PQ; defaults are $G=16$, $\lambda_{\mathrm{cfg}}=0.005$, and $\lambda_\emptyset=0.1$.}
\end{figure}

\paragraph{Group size.}
Figure~\ref{fig:ablation_group_size} shows that increasing $G$ from 4 to 16 raises MuQ monotonically from 0.264 to 0.296. Audiobox-PQ improves overall from 7.966 to 8.123 but dips at $G=8$, so its response is not monotonic. The largest tested group, $G=16$, performs best on both metrics. However, varying $G$ changes both the candidate pool and comparison count, rather than isolating the effect of comparison count.

\paragraph{Guided and null-policy regularization.}
Figures~\ref{fig:ablation_reg_g} and~\ref{fig:ablation_reg_null} vary the regularization coefficients in Equation~\eqref{eq:ar_total_loss}. Raising $\lambda_{\mathrm{cfg}}$ from 0 to 0.005 improves MuQ from 0.268 to 0.296, while Audiobox-PQ changes from 8.134 to 8.123. Similarly, raising $\lambda_\emptyset$ from 0 to 0.1 improves MuQ from 0.265 to 0.296, with Audiobox-PQ decreasing from 8.157 to 8.123. The default coefficients achieve the highest MuQ in their respective sweeps, whereas larger coefficients lower both metrics. These results favor moderate regularization of both the guided policy and its unconditional baseline to improve caption alignment while largely preserving the production-quality score.

\subsection{Text Capabilities after Music-Only RL}

Although our RL training targets music generation alone, Audex models~\citep{kong2026unified} largely retain their existing text capabilities and improve on several text benchmarks. During this RL stage, we optimize the models exclusively on music-generation rollouts using rewards from \model{}, without mixing in text-only training data or introducing text-task objectives.
To assess the effect on text capabilities, Table~\ref{tab:main_text_ablation} compares Audex-30B-A3B and Audex-2B before and after RL across four categories: reasoning on AIME 2025 and 2026~\citep{maa2025aime,maa2026aime}, LiveCodeBench v6~\citep{jain2025livecodebench}, and SciCode~\citep{tian2024scicode}; knowledge on MMLU-Redux~\citep{gema2025we}, MMLU-Pro~\citep{wang2024mmlu}, and GPQA-Diamond~\citep{rein2024gpqa}; alignment on ArenaHard v2~\citep{li2025crowdsourced} and IFBench~\citep{pyatkin2025generalizing}; and agentic ability on $\tau^2$-Bench~\citep{barres2026tau}.

For Audex-30B-A3B, the scores on reasoning, knowledge, and alignment after music-only RL remain close to the base model (within a range of 2.0 points), and $\tau^2$-Bench further improves from 57.2 to 63.1. For Audex-2B, performance improves on most of these benchmarks, including AIME 2025 without tools (68.9 to 73.5), GPQA-Diamond (47.2 to 51.6), ArenaHard v2 (11.9 to 20.4), and $\tau^2$-Bench (41.7 to 49.0). The only declines for Audex-2B are on IFBench (42.6 to 37.2) and LiveCodeBench v6 without tools (64.5 to 63.3). Overall, these results show that music-only RL delivers the music-generation gains in Table~\ref{tab:main_results} while largely preserving the models' existing text capabilities, with improvements on several text tasks despite the absence of text-task training during RL.

\begin{table}[!h]
\centering
\caption{Results on text benchmarks before and after reward-guided optimization with \model{}. For math and code reasoning, each cell reports scores without\,\textbar\,with tool-integrated reasoning; $\diamondsuit$ marks the tool-integrated score.}
\label{tab:main_text_ablation}

\rlTableSetup[1.08]
\begin{tabularx}{0.95\textwidth}{@{}l
        >{\centering\arraybackslash}X
        >{\columncolor{OursRow}\centering\arraybackslash}X
        >{\centering\arraybackslash}X
        >{\columncolor{OursRow}[\tabcolsep][0pt]\centering\arraybackslash}X@{}}
    \toprule
    \shortstack[l]{\textbf{Benchmark} \\ \textbf{}}
     & \shortstack{\textbf{Audex-30B-A3B} \\ \textbf{(base model)}}
     & \shortstack{\textbf{Audex-30B-A3B} \\ \textbf{+ \model (ours)}}
     & \shortstack{\textbf{Audex-2B} \\ \textbf{(base model)}}
     & \shortstack{\textbf{Audex-2B} \\ \textbf{+ \model (ours)}} \\
    \midrule
    \multicolumn{5}{@{}l@{}}{\textbf{Reasoning}} \\
    AIME 2025          & \rltool{91.2|98.3} & \rltool{89.8|97.7} & \rltool{68.9|68.3} & \rltool{73.5|78.4} \\
    AIME 2026          & \rltool{89.4|96.6} & \rltool{87.8|97.0} & -- & -- \\
    LiveCodeBench v6   & \rltool{85.3|86.2} & \rltool{85.0|86.4} & \rltool{64.5|72.7} & \rltool{63.3|73.8} \\
    SciCode            & 35.2 & 35.3 & -- & -- \\
    \midrule
    \multicolumn{5}{@{}l@{}}{\textbf{Knowledge}} \\
    MMLU-Redux         & 86.4 & 85.7 & 70.2 & 72.6 \\
    MMLU-Pro           & 78.9 & 78.6 & 57.0 & 59.8 \\
    GPQA-Diamond       & 74.9 & 75.8 & 47.2 & 51.6 \\
    \midrule
    \multicolumn{5}{@{}l@{}}{\textbf{Alignment}} \\
    ArenaHard v2       & 81.6 & 79.6 & 11.9 & 20.4 \\
    IFBench (prompt)   & 77.8 & 76.8 & 42.6 & 37.2 \\
    \midrule
    \multicolumn{5}{@{}l@{}}{\textbf{Agentic}} \\
    $\tau^2$-Bench     & 57.2 & 63.1 & 41.7 & 49.0 \\
    \bottomrule
\end{tabularx}
\end{table}

\subsection{Out-of-Domain Reward Transfer}
\label{sec:policy_optimization_diffusion}

To test generalization to an unseen generator, we use the frozen \model to optimize the diffusion model of \citet{lee2025etta}, whose outputs were not used to train the judge. We fine-tune the full generative backbone with DiffusionNFT~\citep{zheng2026diffusionnft}, using completed generations and the pairwise rewards in Equation~\eqref{eq:policy_candidate_reward}. The update uses forward-process flow matching with preference weights computed within each caption group. It does not require storing sampling trajectories or differentiating through the sampler. Rollout generation and training use the same CFG scale, and we regularize guided velocity predictions toward those of the frozen initial model. Appendices~\ref{app:etta_policy_optimization_details} and~\ref{app:etta_training_config} provide the optimization details and training settings.

The results are shown in Table \ref{tab:main_results_OOD}. The same frozen \model{} improves the OOD generator on all five automatic metrics and both human ratings, without ever being trained on its generated audio. It achieves the second-highest OVL and REL among the tested rewards. Audiobox-PQ leads in OVL but lowers REL below Base, whereas MuQ-MuLan leads in REL and improves OVL despite declines in three automatic metrics. CMI-RM Alignment and TuneJury also improve all seven scores, but \model{} yields higher OVL, REL, and MuQ than both. These results support reward transfer to an unseen generator, with gains reflected in both automatic and human evaluations.

\begin{table*}[htb]
\centering
\caption{Reward-guided generation results for the OOD generator. \textcolor{red!75!black}{$\downarrow$} marks scores below the Base; $\dagger$ marks the training-reward metric. \model improves all five automatic metrics and both human ratings over the generator's initialization. 
}
\label{tab:main_results_OOD}

\rlTableSetup[1.08]

\resizebox{0.95\textwidth}{!}{%
\begin{tabular}{@{}l*{2}{M{\rlAestheticsColWidth}}ccc*{2}{M{\rlHumanEvalColWidth}}@{}}
\toprule
\multirow{2}{*}{\textbf{Training reward}}
& \multicolumn{2}{c}{\rlAestheticsHeader}
& \multicolumn{2}{c}{\rlCmiHeader}
& \multirow{2}{*}{\rlMuqHeader}
& \multicolumn{2}{c@{}}{\rlHumanEvalHeader}
\\
\cmidrule(lr){2-3}
\cmidrule(lr){4-5}
\cmidrule(lr){7-8}
& \textbf{CE} & \textbf{PQ} & \textbf{Musicality} & \textbf{Alignment} & & \textbf{OVL} & \textbf{REL} \\
\midrule

\rlref{Reference Audio} & \rlref{7.368} & \rlref{7.862} & \rlref{1.883} & \rlref{1.698} & \rlref{0.301} & \rlref{3.765} & \rlref{3.606} \\

\toprule

\rowcolor{BaseRow}
Base (no RL) & 7.075 & 7.549 & 1.126 & 1.358 & 0.279 & 2.879 & 3.100 \\

Audiobox-CE & \rltarget{\textbf{7.342}} & 7.822 & 1.287 & 1.431 & 0.287 & 3.319 & \rlregress{2.842} \\

Audiobox-PQ & 7.108 & \rltarget{\textbf{8.142}} & 1.155 & \rlregress{1.227} & 0.283 & \textbf{3.519} & \rlregress{2.842} \\

CMI-RM Musicality & \rlregress{6.984} & 7.760 & \rltarget{1.276} & 1.380 & 0.293 & 3.039 & \rlregress{2.947} \\

CMI-RM Alignment & 7.256 & 7.818 & \textbf{1.359} & \rltarget{\textbf{1.489}} & 0.295 & 3.279 & 3.211 \\

MuQ-MuLan & \rlregress{6.866} & 7.714 & \rlregress{1.049} & \rlregress{1.233} & \rltarget{\textbf{0.348}} & 3.319 & \textbf{3.474} \\

TuneJury & 7.244 & 7.772 & 1.262 & 1.414 & 0.291 & 3.239 & 3.105 \\

\addlinespace[1pt]

\rowcolor{OursRow}
\textbf{\model{} (ours)} & 7.143 & 7.724 & 1.268 & 1.419 & 0.311 & 3.399 & 3.316 \\

\bottomrule
\end{tabular}
}
\end{table*}

\section{Conclusion}
We introduced \model{}, a caption-conditioned pairwise reward model for instrumental music built around an explicit alignment-first, quality-second criterion: meaningful differences in caption alignment determine preference, while perceptual quality distinguishes comparably aligned candidates. Through complementary supervision from holistic preferences, fine-grained alignment comparisons, and controlled quality comparisons, \model learns to jointly evaluate two candidates and predict A, B, or \tielabel{} rather than assign independent scores. We convert its pairwise preference probabilities into within-caption rewards for reinforcement learning, improving both caption alignment and perceptual quality in Audex-2B and Audex-30B-A3B through CFG-aware policy optimization. The same frozen judge also improves the OOD diffusion-based generator, indicating generalization to unseen generators. Together, these results demonstrate the practical value of making preference priorities explicit in music reward modeling: criterion-driven pairwise judgments provide effective optimization signals across model scales and architectures, helping generators better fulfill user requests while improving listening quality.

\section{Limitations}

Our study evaluates 10-second instrumental clips using an alignment-first, quality-second criterion, rather than unrestricted musical preference. The results cover only the generators and caption distributions tested here. We have not evaluated vocal music, long-form musical structure, or other generation settings. In addition, \model{} reflects relative preferences among sampled opponents rather than absolute musical quality. Future work could explore training two fully decoupled pairwise judges, one comparing the candidates' caption alignment and the other comparing their perceptual quality, and combining their judgments under the same alignment-first, quality-second criterion.

\clearpage

\paragraph{\LARGE Appendix}

\appendix
\section{Judgment Data Construction Details}
\label{app:judgment_data_details}

This appendix provides details omitted from Section~\ref{sec:judgement_data}. The source pools below support holistic and perceptual-quality comparisons; fine-grained alignment uses separate attribute-annotated pools. All candidates are 10-second clips. Besides real data from academic sources, we also draw on synthetic data generated by models including Nemotron-Labs-Audex-2B and Nemotron-Labs-Audex-30B-A3B~\citep{kong2026unified}, referred to as Audex-2B and Audex-30B-A3B, respectively, throughout the main body and the descriptions below.

\subsection{Holistic Preference}
\label{app:holistic_preference}
The holistic preference data in Section~\ref{sec:holistic_preference} contain real--real, real--synthetic, and synthetic--synthetic comparisons (Table~\ref{tab:holistic_summary}). Each sample is a caption-conditioned comparison.

\begin{table}[htbp]
\centering
\caption{Holistic preference data before candidate-order reversal. Real--synthetic and synthetic--synthetic counts are aggregated across subsets.}
\label{tab:holistic_summary}
\small
\setlength{\tabcolsep}{5pt}
\renewcommand{\arraystretch}{1.08}
\begin{tabularx}{\linewidth}{@{}lXrrr@{}}
\toprule
\textbf{Pair type} &
\textbf{Comparison subset} &
\textbf{\# Samples} &
\textbf{Audio hours} &
\textbf{Audio tokens} \\
\midrule
\textbf{Real--real}
& Same-recording excerpts (ties)
& 14,152 & 79 & 7 M \\
{\footnotesize 31,916 total}
& Retrieved similar recording
& 13,166 & 73 & 7 M \\
& Similar-caption crosswise
& 4,598 & 25 & 2 M \\
\addlinespace[6pt]
\textbf{Real--synthetic}
& Same-caption pairs
& 50,577 & 281 & 26 M \\
\addlinespace[6pt]
\textbf{Synthetic--synthetic}
& Cross-model / cross-seed
& 80,834 & 450 & 40 M \\
\midrule
\multicolumn{2}{@{}l}{\textbf{Total}} & 163,327 & 908 & 82 M \\
\bottomrule
\end{tabularx}
\end{table}

\subsubsection{Candidate Pre-selection and Expert Annotation}

\paragraph{Metric-based candidate preselection.}
For metric-based preselection, we use MuQ-MuLan~\citep{zhu2025muq} for caption--audio alignment and Audiobox-PQ~\citep{tjandra2025meta} for perceptual quality. Metrics are used only for candidate selection, not for label construction.

\paragraph{Expert annotation.}
Music experts compare each selected pair under the shared caption and assign a label in $\{\mathrm{A},\mathrm{B},\tielabel{}\}$ using the alignment-first, quality-second criterion. Candidate order is randomized. Within each construction family, we retain only pairs whose expert labels agree with the intended preference direction or tie relation.

\subsubsection{Real--Real Comparisons}

\paragraph{Same-recording excerpts.}

For source excerpts longer than 25 seconds, we randomly sample two 10-second segments from the same recording and pair them under their shared caption. We retain only pairs that experts label as \tielabel{}.

\paragraph{Retrieved similar recordings.}
Given a caption--audio pair $(c_A,x_A)$, we search real excerpts from the same source collection, excluding the original recording. We retrieve the five candidates $x_B$ with the highest alignment similarities to $c_A$.
One or two retrieved candidates are sampled to form comparisons with $x_A$ as the intended winner, after which candidate positions are randomized.

\paragraph{Similar-caption crosswise comparisons.}
We also use $c_B$, the caption associated with a retrieved candidate $x_B$. Both original caption--audio pairs, $(c_A,x_A)$ and $(c_B,x_B)$, must have alignment scores of at least $0.45$; the crossed pairs, $(c_A,x_B)$ and $(c_B,x_A)$, must score $0.1$--$0.2$ lower than their respective originals. With the same top-five retrieval and random sampling procedure, each audio pair yields two comparisons: $(c_A,x_A,x_B)$ favors $x_A$, whereas $(c_B,x_A,x_B)$ favors $x_B$. We deduplicate by ordered winner--loser identity.

\subsubsection{Real--Synthetic Comparisons}

We pair real excerpts with outputs generated from their captions, including those from Audex-2B and Audex-30B-A3B. We retain real-preferred, generated-preferred, and tie pairs according to the expert annotation.

\subsubsection{Synthetic--Synthetic Comparisons}

We construct cross-model comparisons by pairing outputs from different models under the same caption. We also form same-model comparisons between independent Audex-2B outputs, using different random seeds while keeping the caption and default inference configuration fixed.

\subsection{Fine-grained Alignment}
\label{app:fine_grained_alignment}

The fine-grained data in Section~\ref{sec:fine_grained_alignment} use attribute-annotated real recordings. Each caption specifies one attribute, and the two recordings may differ in other properties. Reference annotations determine the labels; auxiliary estimators and classifiers verify their local consistency within the selected 10-second clips.

Non-ties are described as $(c,x_A,x_B,\mathrm{A})$, where $x_A$ matches the caption and $x_B$ is a verified negative; the matching side is balanced in stored examples. Ties, where included, pair two verified matches. Pairs stay within the same source collection to reduce recording-domain shortcuts.
Table~\ref{tab:fine_grained_summary} reports the number of comparisons for each task.

\begin{table}[htbp]
\centering
\caption{Fine-grained alignment data by task. Counts before candidate-order reversal.}
\label{tab:fine_grained_summary}

\small
\setlength{\tabcolsep}{8pt}
\renewcommand{\arraystretch}{1.10}

\begin{tabular}{@{}lrrr@{}}
\toprule
 & \textbf{\# Samples} & \textbf{Audio hours} & \textbf{Audio tokens} \\
\midrule

Tempo                      & 23,747 & 132 & 12 M \\
Instrument                 & 4,322 & 24 & 2 M \\
Key                        & 15,675 & 87 & 8 M \\
Chord                      & 3,358 & 19 & 2 M \\
Genre                      & 3,865 & 21 & 2 M  \\
Mood                       & 14,185 & 79 & 7 M \\

\midrule
\textbf{Total}             & 65,152 & 362 & 33 M \\
\bottomrule
\end{tabular}

\end{table}

\subsubsection{Tempo}

\paragraph{Source labels and verification.}
The tempo pool includes reference tempi obtained from expert annotations and manually verified beat annotations. We consolidate these annotations into a single reference tempo for each excerpt and retain only excerpts with reliable reference tempi in the range of 65--185 BPM.

Numerically different tempi can correspond to plausible metrical levels of the same recording. To avoid treating these alternatives as negatives, we define
\begin{equation*}
\mathcal{E}(s)=\mathcal{M}(s)\cup\left\{\alpha b_s:\alpha\in\left\{\frac{1}{3},\frac{1}{2},\frac{2}{3},\frac{3}{4},\frac{4}{3},\frac{3}{2},2,3\right\}\right\},
\end{equation*}
where $b_s$ is the reference tempo and $\mathcal{M}(s)$ contains all annotated metrical levels, including those below the agreement threshold used for reference selection. The set $\mathcal{M}(s)$ is empty when no multi-level annotations are available. Positive selection uses the stricter reference tempo, whereas $\mathcal{E}(s)$ prevents plausible alternatives from being treated as negatives.

We extract non-overlapping 10-second clips, remove silent excerpts, and verify local tempo consistency with DeepRhythm~\citep{foroughmand2019deep}. A positive anchor requires an estimate within $5\%$ of its recording's reference tempo; estimates are also checked against $\mathcal{E}(s)$ for consistency with plausible alternatives.

\paragraph{Pair construction.}
The caption states the rounded reference BPM of $x_A$, for example, ``a piece of music at 120 BPM.'' A negative $x_B$ comes from a different recording in the same split. Its reference tempo must differ from the caption BPM by a larger-to-smaller ratio of at least $1.2$, and neither its plausible metrical tempi nor its DeepRhythm estimate may fall within $8\%$ of the target. Ratios in $[1.2,1.45]$ define \emph{near} negatives, and ratios above $1.45$ define \emph{far} negatives. For the multi-level annotation pool, pairing preferentially stays within genre to reduce genre and timbre shortcuts.

Ties pair independently verified anchors from different recordings whose reference tempi round to the same caption BPM. 

\subsubsection{Instrument}

\paragraph{Source labels and verification.}
We construct separate lead-instrument and solo-instrument pools. The lead-instrument pool uses 10-second excerpts from multi-instrument recordings with human predominant-instrument annotations, excluding voice-labeled clips. For negative selection, we aggregate instrument labels across all annotated excerpts of each song, including those excluded from the positive pool. The solo-instrument pool uses 10-second excerpts with sparse instrument-presence annotations. We screen these excerpts for solo performances, excluding vocal, mixed-instrument, and ambiguous examples while preserving the original instrument labels.

\paragraph{Pair construction.}
Lead-instrument captions specify the predominant instrument, for example, ``a piece of music led by the violin'' or ``the saxophone carries the main melody.'' The target must appear in $x_A$'s excerpt-level labels and be absent from the song-level label union of $x_B$.

Solo-instrument captions describe exclusive presence, for example, ``a solo piano piece'' or ``a track featuring only the guitar.'' Lead-oriented templates are also valid for solo performances, but non-melodic instruments such as drums and cymbals use only non-melodic templates. Here, $x_A$ is a curated solo of instrument $X$, and $x_B$ is a curated solo of another instrument $Y\neq X$. We reject negatives whose original annotations provide conflicting evidence of $X$'s presence.

Negatives are \emph{hard} within an instrument family and \emph{easy} across families. The lead-instrument grouping covers strings, acoustic and electric guitars, keyboards, and winds; the solo-instrument grouping covers bowed strings, plucked strings, keyboards, winds, and percussion. All 4,322 comparisons are non-ties, comprising 2,006 lead-instrument and 2,316 solo-instrument comparisons.

\subsubsection{Key}

\paragraph{Source labels and verification.}
Reference labels are normalized to the 24 major and minor keys with canonical enharmonic pitch classes, for example, D$\sharp$ and E$\flat$. Ambiguous or unmappable labels are discarded.

We apply S-key~\citep{kong2025skey} to 10-second windows with a 5-second hop to verify recording-level labels locally. A recording is retained only when more than half its window predictions agree with its reference key; a retained window additionally requires an agreeing prediction with confidence at least $0.7$. 

\paragraph{Pair construction.}
The caption specifies the key of $x_A$, for example, ``a piece of music in C major.'' Different templates and enharmonic spellings may be used, while the underlying key representation is kept canonical. A negative $x_B$ is required to have a different verified key from $x_A$. We vary the similarity of negative pairs according to the number of diatonic pitch classes shared by the two keys, with fewer shared pitch classes corresponding to more distinct negatives and six shared pitch classes to closely related negatives. Parallel major and minor keys are also included as closely related negatives because they share the same tonic but differ in mode. Relative major and minor keys are excluded because they have identical diatonic pitch-class sets and can be ambiguous in short excerpts when tonic cues are weak. For tie samples, $x_B$ is drawn from a different recording with the same key as $x_A$.

\subsubsection{Chord}

\paragraph{Source labels and verification.}

Chord labels are reduced to major and minor triads. Qualities containing a major triad, including dominant and major-seventh extensions, map to major chords; qualities containing a minor triad map to minor chords. We ignore inversions and canonicalize enharmonic roots. 

Ten-second windows start at annotated chord boundaries. Boundary fragments shorter than 40 ms are ignored to avoid floating-point artifacts. Each retained chord must be audible for at least $0.8$ seconds, no chord may occupy more than $4.5$ seconds, and annotation gaps cannot exceed $0.05$ seconds. Sequences must be strictly periodic with fundamental period $p\in\{3,4,5\}$, contain at least three distinct chords, and include a full cycle followed by evidence of repetition. 

\paragraph{Pair construction.}
The caption names the first complete cycle heard from the beginning of $x_A$, for example, ``a song with an Am-F-C-G chord progression.'' Progressions are equivalent up to cyclic rotation because loops have no privileged starting point. Pairing uses canonical rotations, while captions retain the heard rotation. We accept a negative $x_B$ only when no rotation of the target progression occurs contiguously in its loop and the converse containment test also passes. This excludes rotational equivalents and embedded sub-progressions.

To construct challenging negatives, we include pairs drawn from different sections of the same recording, as well as pairs whose progressions have equal periods and differ in exactly one aligned chord, use the same chord set in a non-rotationally equivalent order, or share the same interval-and-quality pattern under different absolute roots. Among the remaining valid negatives, we distinguish cases sharing at least two chords from those sharing at most one. Except for pairs drawn from different sections of the same song, negative candidates come from different recordings. Ties are formed across different songs when both clips contain the same rotation-equivalent progression.

\subsubsection{Genre}

\paragraph{Source labels and verification.}

We encode genre families and parent–child relationships to distinguish hierarchically related labels from genuinely contradictory ones. For example, ambient, house, techno, trance, and drum and bass belong to the broader electronic family, with several of them also treated as descendants of electronic or dance. Coarse-grained or overlapping labels—including folk-country, funk/soul/R\&B, alternative, and disco—are excluded from the target label set but retained when screening negative candidates. The final target set consists of ambient, classical, dance, electronic, hip-hop, jazz, metal, pop, rock, and trance. 

\paragraph{Pair construction.}
The caption specifies $x_A$'s verified genre, for example, ``a jazz track'' or ``music in the style of metal.'' A negative $x_B$ must have recording-level labels containing neither the target genre nor any of its descendants. 

Negative pairs are constructed either across genre families or between safely distinguishable sibling genres, such as ambient versus techno or jazz versus blues. Parents are never contrasted with their descendants; for example, electronic is not paired against one of its own subgenres as a negative. Ties pair independently verified positives for the target genre from different recordings.

\subsubsection{Mood}

\paragraph{Source labels and verification.}
We consider seven attributes: acoustic, aggressive, electronic, happy, party, relaxed, and sad. We extract 10-second windows with a 5-second hop, excluding the first and last \(5\%\) of each recording, and verify them using attribute-specific EffNet classifiers~\citep{alonso2020tensorflow}. We calibrate confidence thresholds separately for each attribute and retain only windows whose source labels agree with the classifier scores: positive examples carry the target label and score above the positive threshold, whereas negative examples carry an explicit negative label and score below the negative threshold.

\paragraph{Pair construction.}
Captions describe a single target attribute using varied templates and synonyms, such as \emph{cheerful}, \emph{upbeat}, or \emph{joyful} for happy; \emph{melancholic} or \emph{sorrowful} for sad; and \emph{calm}, \emph{mellow}, or \emph{soothing} for relaxed. For non-tie pairs, \(x_A\) is a verified positive for the target attribute, while \(x_B\) has an explicit negative label for that attribute and a classifier score below its negative threshold. Among these eligible negatives, some are also verified positives for a predefined contrasting attribute: happy versus sad, relaxed versus aggressive, party versus relaxed or sad, and acoustic versus electronic. The remaining negatives are drawn from other clips that meet the same label and score requirements for the target attribute. 
For ties, we instead pair independently verified positives for the target attribute from different recordings.

\subsection{Perceptual Quality}
\label{app:perceptual_quality}

The quality data in Section~\ref{sec:perceptual_quality} contain 59,239 comparisons between variants of the same source clip (Table~\ref{tab:perceptual_quality_summary}). We assign the preferred label to the variant with no additional degradation or lower severity within the same degradation family; no ties are included.

\begin{table}[htbp]
\centering
\caption{Perceptual-quality data by task and audio source. Each sample compares two variants of the same source clip under a shared caption, with no tie labels. Counts before candidate-order reversal.}
\label{tab:perceptual_quality_summary}

\small
\setlength{\tabcolsep}{7pt}
\renewcommand{\arraystretch}{1.08}

\begin{tabular}{@{}llrrr@{}}
\toprule
\textbf{Task} & \textbf{Audio source} & \textbf{\# Samples}
& \textbf{Audio hours} & \textbf{Audio tokens} \\
\midrule
Normal vs. degraded & Real      & 19,739 & 109 & 10 M \\
Normal vs. degraded & Generated & 9,873 & 55 & 5 M \\
Light vs. heavy      & Real      & 19,755 & 110 & 10 M \\
Light vs. heavy      & Generated & 9,872 & 55 & 5 M \\
\midrule
\textbf{Total} & & 59,239 & 329 & 30 M \\
\bottomrule
\end{tabular}
\end{table}

\subsubsection{Source Screening and Shared Preprocessing}

We require source Audiobox-PQ scores of at least $6.0$ to reduce cases where an added degradation masks existing artifacts and improves perceived quality. Scores determine source eligibility only; degraded candidates are not rescored. Both candidates undergo the same preprocessing to 16-kHz mono, 16-bit PCM waveforms, with peaks limited to $0.999$, avoiding sample-rate or channel-format cues to the preferred side.

\subsubsection{Normal-versus-Degraded Comparisons}

One candidate receives only shared preprocessing, while the other additionally receives one of the 15 presets in Table~\ref{tab:quality_degradation_presets}. We assign one preset per source clip and prefer the candidate without additional degradation. Here, ``normal'' does not mean artifact-free audio. The retained normal-versus-degraded subset contains 19,739 real-source and 9,873 generated-source comparisons.

\begin{table*}[t]
\centering
\caption{The 15 presets used for normal-versus-degraded comparisons. Presets cover different artifact types and are not treated as a globally ordered quality scale or directly compared against one another.}
\label{tab:quality_degradation_presets}

\scriptsize
\setlength{\tabcolsep}{6pt}
\renewcommand{\arraystretch}{1.18}

\begin{tabularx}{\textwidth}{
    @{}
    L{0.10\textwidth}
    Y
    L{0.28\textwidth}
    @{}
}
\toprule
\textbf{Preset} &
\textbf{Processing chain} &
\textbf{Intended perceptual effect} \\
\midrule

\texttt{lp5k}
& Low-pass at 5 kHz
& Mild loss of high-frequency detail \\

\texttt{lp35n}
& Low-pass at 3.5 kHz; add pink noise with peak amplitude 0.02
& Reduced brightness with audible background noise \\

\texttt{mild}
& Low-pass at 5.8 kHz; MP3 at 32 kbps
& Mild lossy-coding artifacts \\

\texttt{medium}
& Low-pass at 3.8 kHz; resample to 8 kHz; MP3 at 16 kbps
& Stronger bandwidth loss and underwater-like coding artifacts \\

\texttt{phone}
& Band-pass from 300 to 3,400 Hz; GSM encode--decode
& Telephone-bandwidth audio \\

\texttt{crush7}
& Low-pass at 4.2 kHz; 7-bit crushing with mixture weight 0.6;
  MP3 at 24 kbps
& Moderate digital granularity \\

\texttt{muffled}
& Low-pass at 2.5 kHz; resample to 8 kHz; MP3 at 8 kbps
& Severe muffling and compression artifacts \\

\texttt{radio}
& Band-pass from 400 to 1,800 Hz; apply $+8$ dB gain and hard clipping;
  add pink noise with peak amplitude 0.03
& AM-radio-like distortion \\

\texttt{crush4}
& Low-pass at 3 kHz; 4-bit crushing with mixture weight 1.0;
  MP3 at 16 kbps
& Strong digital quantization artifacts \\

\texttt{warbly}
& Resample to 8 kHz; Opus at approximately 9 kbps
& Warbling or robotic coding artifacts \\

\texttt{snr20}
& Add white noise at 20-dB SNR
& Mild additive noise \\

\texttt{snr10}
& Add white noise at 10-dB SNR
& Strong additive noise \\

\texttt{clip}
& Peak-normalize; apply drive factor $\times 4$ and hard clipping;
  restore the original RMS
& Nonlinear clipping distortion \\

\texttt{plr}
& Remove 10\% of 40-ms packets with 3-ms boundary ramps
& Intermittent dropouts \\

\texttt{xcodec}
& XCodec1 encode--decode at 2.0 kbps using four codebooks
& Neural-codec reconstruction artifacts \\

\bottomrule
\end{tabularx}
\end{table*}

\subsubsection{Light-versus-Heavy Comparisons}

Each source clip is assigned one of the eight degradation families in Table~\ref{tab:quality_severity_ladders}. We sample two severity levels, render only those variants, and prefer the lighter one. Comparisons never cross degradation families. For four-level ladders, levels one, two, or three steps apart are sampled with probabilities $50\%$, $30\%$, and $20\%$; three-level ladders use distances of one and two with probabilities $60\%$ and $40\%$. Adjacent levels provide the hardest intended comparisons. This task contributes 19,755 real and 9,872 generated comparisons.

\begin{table}[htb]
\centering
\caption{Ordered degradation families used for light-versus-heavy comparisons.}
\label{tab:quality_severity_ladders}
\small
\renewcommand{\arraystretch}{1.2}
\begin{tabular}{@{}l@{\qquad}l@{}}
\toprule
\textbf{Family} & \textbf{Severity ladder (lighter $\rightarrow$ heavier)} \\
\midrule
Low-pass     & 6.0 $\rightarrow$ 4.5 $\rightarrow$ 3.0 $\rightarrow$ 2.0 kHz \\
Noise        & 30 $\rightarrow$ 20 $\rightarrow$ 10 $\rightarrow$ 0 dB SNR \\
MP3          & 48 $\rightarrow$ 32 $\rightarrow$ 16 $\rightarrow$ 8 kbps (16 kHz) \\
Opus         & 24 $\rightarrow$ 12 $\rightarrow$ 9 kbps (8 kHz) \\
Bit crushing & 8 $\rightarrow$ 6 $\rightarrow$ 4 $\rightarrow$ 3 bits \\
Clipping     & $\times2 \rightarrow \times4 \rightarrow \times8$ drive \\
Packet loss  & 5\% $\rightarrow$ 10\% $\rightarrow$ 20\% (40-ms packets) \\
XCodec       & 4.0 $\rightarrow$ 2.0 $\rightarrow$ 1.0 $\rightarrow$ 0.5 kbps (8 / 4 / 2 / 1 codebooks) \\
\bottomrule
\end{tabular}
\end{table}

\subsubsection{Degradation Operators}

Low-pass and high-pass filtering use second-order Butterworth filters in second-order-section form; band-pass effects compose both. MP3 uses constant-bitrate LAME encoding through libsndfile. Opus and GSM use 8-kHz coding, with effective Opus rates of approximately 25, 12, and 9.4 kbps for the nominal settings in Table~\ref{tab:quality_severity_ladders}. MP3, Opus, and GSM outputs are cross-correlation-aligned to remove codec delay and restore the input sample count.

White-noise amplitude is set from measured signal power and the target SNR; compound pink-noise presets use fixed peak amplitudes. Bit crushing applies $\mu$-law companding ($\mu=100$) before quantization. Clipping peak-normalizes the waveform, applies the specified drive and hard clipping, and restores the original RMS to reduce loudness shortcuts. Packet loss zeros selected 40-ms packets with 3-ms cosine boundary ramps.

\section{\model Training and Implementation Details}

\subsection{Audex Backbone and Pairwise-Judge Adaptation}
\label{app:judge_backbone}

\paragraph{Backbone.}
We build \model on Audex-2B~\citep{kong2026unified}, an audio-language model supporting both audio understanding and generation. Its language backbone is a dense decoder-only Transformer with 28 layers, a hidden dimension of 2,048, and a feed-forward dimension of 9,216. It uses grouped-query attention with 16 query heads and 8 key--value heads, RMSNorm, squared-ReLU activations, and rotary positional embeddings with a base of $10^8$. Linear layers are bias-free, and input and output embeddings are untied.

\paragraph{Audio representation.}
We use Audex's AF-Whisper audio encoder, inherited from Audio Flamingo 3~\citep{ghosh2026audio}. Each 10-second candidate is resampled to 16\,kHz and zero-padded to a 30-second encoder window, yielding 750 continuous feature vectors of dimension 1,280 at 25\,Hz. A two-layer MLP adapter projects these features into the language model's 2,048-dimensional embedding space. The two candidates are encoded separately and presented together with the caption and comparison instructions in a shared context.

\paragraph{Judge adaptation.}
We retain the pretrained architecture and language-model output head without adding a scalar reward head. During pairwise-judgment specialization, we fine-tune the full language model, including its token embeddings, and the audio projection adapter, while keeping AF-Whisper frozen.

\subsection{Pairwise Input Format and Decision-Only Supervision}
\label{app:judge_input}

All three judgment-data families share the comparison prompt shown below. The placeholders \texttt{<sound-1>} and \texttt{<sound-2>} mark the positions where the projected audio features of $x_A$ and $x_B$, respectively, are inserted.

\begin{promptbox}
\small
Given the caption: \{caption\}\\

Compare Audio A <sound-1> and Audio B <sound-2> as 10-second instrumental caption-conditioned music candidates.\\

Judge primarily by caption alignment: genre/style, timbre or instrumentation, mood, rhythm/groove, energy, broad tempo, and overall musical behavior. Treat exact BPM, key, chords, and narrowly specified instruments as soft evidence; do not invent them if uncertain. Penalize prominent lead vocals or lyrical singing unless the caption allows vocal-like textures. Use musical quality only as a tiebreaker when alignment is close, considering coherence, timing, mix clarity, artifacts, and musical intentionality. Choose Tie if alignment and quality are comparable or evidence is insufficient. \\

Output only valid JSON:
\par
\texttt{\{"decision":"<A|B|Tie>"\}}

\end{promptbox}

For each pairwise example, the assistant target is a JSON object containing only the \texttt{decision} field, with value \texttt{A}, \texttt{B}, or \texttt{Tie}, and no reasoning trace. We apply autoregressive cross-entropy to the assistant response, including its formatting and end-of-turn tokens, while masking all system, user, and audio-input positions.

\subsection{Two-Stage Training}
\label{app:judge_training}

\paragraph{Stage I: Music Understanding.}
Stage~I uses audio- and text-conditioned text generation without pairwise-preference supervision. The training mixture focuses on music understanding, covering question answering, captioning, chord recognition, tempo and key estimation, and lyrics- and MIDI-related tasks. Supplementary tasks include general audio understanding, speech recognition and translation, and text-only instruction following.

\paragraph{Stage II: Pairwise-Judgment Specialization.}
Starting from the Stage-I checkpoint, we fine-tune \model on the judgment data constructed in Appendix~\ref{app:judgment_data_details}, using the decision-only supervision described in Appendix~\ref{app:judge_input}. Stage~II is substantially smaller than Stage~I and specializes the model's music-understanding capabilities into an alignment-first, quality-second comparison policy.

\paragraph{Judgment-data mixture.}
Rather than sampling examples in proportion to raw dataset size, we choose mixture weights according to the comparison behavior each component is intended to reinforce. Holistic comparisons anchor broad preference judgments, while same-caption synthetic comparisons receive additional emphasis because they closely match the within-prompt rollout comparisons encountered during downstream preference optimization. Fine-grained examples retain sensitivity to explicit caption constraints and enforce the intended priority of alignment over perceptual quality.

We sample perceptual-quality supervision less aggressively than alignment-focused supervision so that easily detected production artifacts do not dominate subtler semantic distinctions. Within the quality component, we place relatively greater emphasis on generated-domain examples, which more closely match the audio distribution encountered during downstream reward optimization.

\paragraph{Tie calibration.}
The explicit \tielabel{} option allows the judge to abstain when the difference between candidates falls below its effective comparison resolution. Forced choices can become order-sensitive and introduce noisy preference signals into downstream optimization. We therefore emphasize \tielabel{} supervision in same-caption synthetic and fine-grained comparisons, where genuine ambiguity is more likely, rather than distributing it uniformly across comparison families. Non-tie supervision remains dominant to avoid overproducing ties on informative within-caption comparisons. The overall non-tie:tie ratio after weighting is 10:1.

\paragraph{Candidate-order augmentation.}
Each comparison is included in both candidate orders with equal sampling weight, exchanging the $\mathrm{A}/\mathrm{B}$ labels and leaving \tielabel{} unchanged.

\paragraph{Capability retention.}
During Stage~II, we interleave pairwise judgment data with non-comparison audio- and music-understanding examples. These examples ask the model to interpret a single audio clip and produce a textual response, rather than compare two candidates and predict $\mathrm{A}$, $\mathrm{B}$, or \tielabel{}. We additionally include music-theory question answering and general text instruction data. This continued supervision is intended to retain the listening, music--language understanding, and instruction-following capabilities underlying pairwise judgment while the model specializes in preference prediction.

\section{Policy Optimization Details}

This appendix supplements Section~\ref{sec:policy_optimization} with reward-computation details and the update objectives for Audex and the diffusion model. We use the candidate reward defined in Equation~\eqref{eq:policy_candidate_reward} throughout. Hyperparameters and computational settings are reported in Appendix~\ref{app:training_config}.

\subsection{Reward Computation and Properties}
\label{app:shared_reward}

\paragraph{Order averaging and reward properties.}
Using the decision probabilities defined in Section~\ref{sec:policy_optimization}, write $\mathbf q_{ij}=q_\phi(\cdot\mid c,x_i,x_j)$ and let $S(q^A,q^B,q^{\tielabel{}})=(q^B,q^A,q^{\tielabel{}})$ exchange the presentation slots. The order-averaged distribution is
\begin{equation}
    \overline{\mathbf q}_{ij}
    = \frac{1}{2}\left[\mathbf q_{ij}+S(\mathbf q_{ji})\right].
    \label{eq:app_ar_probability_fusion}
\end{equation}
Its A and B components are the main-text probabilities $p_{ij}$ and $p_{ji}$, respectively, so the margin is
\begin{equation}
    m_{ij}=p_{ij}-p_{ji}
    =\overline q_{ij}^{A}-\overline q_{ij}^{B}.
\end{equation}
Equation~\eqref{eq:policy_candidate_reward} averages these margins over retained opponents. The margins satisfy $m_{ji}=-m_{ij}$ and $|m_{ij}|\leq 1-\overline q_{ij}^{\tielabel{}}$. Under complete all-pairs comparison, every candidate has $G-1$ opponents, and the group rewards satisfy the zero-sum property:
\begin{equation}
    \sum_{i=1}^{G}r_i
    = \frac{1}{G-1}\sum_{1\leq i<j\leq G}(m_{ij}+m_{ji})
    = 0.
\end{equation}

\paragraph{Decision-probability extraction for Audex.}
For each presentation order, the reward implementation greedily generates a decision-only response and locates the first label-bearing position after the \texttt{decision} key within the first 128 generated steps, skipping a standalone quote or empty token when necessary. We apply vocabulary softmax at that position, retain the 50 highest-probability tokens, and sum their probabilities into A, B, and \tielabel{} buckets according to whether their decoded strings begin with A, B, or T after removing surrounding whitespace and leading quotation marks. Renormalizing the three masses gives $q_\phi(\cdot\mid c,x_i,x_j)$. These are decision-position estimates, not complete-label sequence likelihoods; the \tielabel{} estimate uses T-prefix token mass. 

\paragraph{Within-caption statistics.}
For a caption group in which all $G$ candidate rewards are defined, both updates use
\begin{equation}
    \mu_c=\frac{1}{G}\sum_{j=1}^{G}r_{c,j}, \qquad
    \sigma_c=\operatorname{Std}\left(\{r_{c,j}\}_{j=1}^{G}\right).
    \label{eq:app_group_reward_statistics}
\end{equation}
The Audex and diffusion objectives below transform these shared rewards into sequence advantages and preference weights, respectively.

\subsection{In-Domain Optimization: Audex}

\subsubsection{CFG-Aware Sequence Optimization}
\label{app:ar_policy_update}

The update applies to both Audex-2B and Audex-30B-A3B. We retain the codec-sequence and decoded-audio notation $\mathbf a_{c,i}$ and $x_{c,i}$ from Section~\ref{sec:autoregressive}, and let $T_{c,i}$ count valid generated tokens.

\paragraph{Codec validity.}
Before judging, we truncate each sequence at the audio-generation end marker and check that it contains at least one complete frame and that every codec ID lies within its corresponding residual-vector-quantization (RVQ) codebook. A valid candidate receives margin $+1$ against an invalid candidate, whose margin is $-1$; two invalid candidates receive margin $0$. These pairs bypass the judge but remain in the reward sum and comparison count. They can be represented in Equation~\eqref{eq:app_ar_probability_fusion} by unit mass on the valid candidate's win, or on \tielabel{} when both are invalid. These assigned distributions are not judge predictions.

\paragraph{Advantages and group selection.}
Using Equation~\eqref{eq:app_group_reward_statistics}, we compute
\begin{equation}
    \widehat A_{c,i}
    =\frac{r_{c,i}-\mu_c}{\max(\sigma_c,\sigma_{\mathrm{floor}})}.
\end{equation}
The floor $\sigma_{\mathrm{floor}}$ limits amplification of small reward differences. Audex-2B discards entire groups with insufficient reward variation and samples replacements within a bounded budget; Audex-30B-A3B does not use this filtering or resampling. Normalization never pools candidates from different captions, and rewards and advantages remain fixed during the update. Appendix~\ref{app:ar_training_config} gives the model-specific settings.

\paragraph{Guided likelihoods and gradient paths.}
We evaluate Equation~\eqref{eq:ar_cfg_policy} on the same sampled tokens and prefixes for the current, old, and reference policies. All use the rollout guidance scale, temperature, and codebook-phase mask, with full softmax over the codec-valid support and no top-$k$ or top-$p$ truncation. For the GSPO gradient, we use
\begin{equation}
    \widetilde{\mathbf z}_{\theta,t}^{\mathrm{cfg}}
    = \gamma\mathbf z_{\theta,t}^{c}
    +(1-\gamma)\operatorname{sg}\left(\mathbf z_{\theta,t}^{\emptyset}\right),
\end{equation}
where $\operatorname{sg}$ is the identity in the forward pass with zero derivative. Applying the same masked softmax to $\widetilde{\mathbf z}_{\theta,t}^{\mathrm{cfg}}/\tau$ preserves the probabilities in Equation~\eqref{eq:ar_cfg_policy} while stopping reward gradients through the current null computation.

\paragraph{Sequence-level updates.}
Let $\mathcal B$ be a batch of retained caption groups, $B=|\mathcal B|$, and $h_{c,i,t}=(c,\mathbf a_{c,i,<t})$. The old guided policy $\pi_{\theta_{\mathrm{old}}}^{\mathrm{cfg}}$ generates the rollout batch and is held fixed during its update. The length-normalized sequence ratio and GSPO loss~\citep{zheng2025gspo} are
\begin{equation}
    \rho_{c,i}(\theta) = \exp\left[\frac{1}{T_{c,i}} \sum_{t=1}^{T_{c,i}} \log \frac{\pi_\theta^{\mathrm{cfg}}(a_{c,i,t}\mid h_{c,i,t})}{\pi_{\theta_{\mathrm{old}}}^{\mathrm{cfg}}(a_{c,i,t}\mid h_{c,i,t})}\right],
\end{equation}
\begin{equation}
    \mathcal L_{\mathrm{GSPO}}(\theta) = -\frac{1}{BG} \sum_{c\in\mathcal B} \sum_{i=1}^{G} \min\left\{\rho_{c,i}(\theta)\widehat A_{c,i},\; \operatorname{clip}\bigl(\rho_{c,i}(\theta),1-\epsilon_-,1+\epsilon_+\bigr)\widehat A_{c,i}\right\},
\end{equation}
where $\epsilon_-$ and $\epsilon_+$ are the lower and upper clipping widths. Each batch receives one optimizer step, followed by synchronization to the rollout engine and fresh sampling. Thus, current and old parameters match at loss evaluation, giving $\rho_{c,i}(\theta)\simeq 1$ up to numerical error and normally inactive clipping. This does not eliminate the policy gradient: old likelihoods are fixed while current likelihoods receive gradients. Each valid generated token shares the sequence advantage with $1/T_{c,i}$ length normalization.

\subsubsection{Guided and Null-Policy Regularization}
\label{app:ar_regularization}

Both penalties in Equation~\eqref{eq:ar_total_loss} use the frozen SFT initialization as their reference, distinct from the old policy refreshed for each rollout batch.

\paragraph{Sampled penalties.}
Using the same codec-valid support, the current null policy is
\begin{equation}
    \pi_\theta(a_t\mid\emptyset,\mathbf a_{<t})
    = \left[\operatorname{softmax}\left(\mathbf z_{\theta,t}^{\emptyset}/\tau\right)\right]_{a_t},
\end{equation}
with the reference null policy defined analogously. On each token and prefix from the old guided rollout, we evaluate
\begin{equation}
    \begin{aligned}
        \Delta_{c,i,t}^{\mathrm{cfg}}
        &= \log\frac{\pi_{\mathrm{ref}}^{\mathrm{cfg}}(a_{c,i,t}\mid c,\mathbf a_{c,i,<t})}
        {\pi_\theta^{\mathrm{cfg}}(a_{c,i,t}\mid c,\mathbf a_{c,i,<t})}, \\
        \Delta_{c,i,t}^{\emptyset}
        &= \log\frac{\pi_{\mathrm{ref}}(a_{c,i,t}\mid\emptyset,\mathbf a_{c,i,<t})}
        {\pi_\theta(a_{c,i,t}\mid\emptyset,\mathbf a_{c,i,<t})}.
    \end{aligned}
\end{equation}
The null term replaces the caption with its length-matched null prompt. We use the nonnegative penalty $k_3$ with input and output caps:
\begin{equation}
    \begin{aligned}
        k_3(u)&=\exp(u)-1-u, \\
        \kappa(u)&=\min\left\{k_3\left(\operatorname{clip}(u,-d_{\max},d_{\max})\right),k_{\max}\right\},
    \end{aligned}
\end{equation}
where $d_{\max}>0$ and $k_{\max}>0$. The regularizers are
\begin{equation}
    \mathcal L_{\mathrm{reg}}^{s}(\theta)
    = \frac{1}{|\mathcal T|}\sum_{(c,i,t)\in\mathcal T}
    \kappa\left(\Delta_{c,i,t}^{s}\right),
    \qquad s\in\{\mathrm{cfg},\emptyset\},
\end{equation}
where $\mathcal T$ contains valid generated-token positions, excluding caption and padding tokens. Unlike the sequence-normalized GSPO loss, these penalties are averaged directly over tokens. The null regularizer backpropagates through current null-policy log probabilities; it does not reuse detached null values from the GSPO computation.

\paragraph{Relationship to KL divergence.}
For normalized distributions $p$ and $q$ with common support, the uncapped function satisfies
\begin{equation}
    \mathbb E_{a\sim p}\left[k_3\left(\log\frac{q(a)}{p(a)}\right)\right]
    = D_{\mathrm{KL}}(p\|q).
\end{equation}
At a fixed token history, taking $p=\pi_\theta^{\mathrm{cfg}}$ and $q=\pi_{\mathrm{ref}}^{\mathrm{cfg}}$ gives a guided-policy KL interpretation when actions are sampled from $p$. Although current and old guided policies match before the update, our penalties include numerical caps and, for Audex-2B, reward-dependent group selection. The null penalty additionally uses guided rather than null-policy samples. We therefore describe both terms as sampled, KL-inspired regularizers, not unbiased estimates of their respective policy KL divergences. Appendix~\ref{app:ar_training_config} reports their settings, and Section~\ref{app:group_regularization_ablation} analyzes coefficient sensitivity.

\subsection{Out-of-Domain Reward Transfer: Diffusion Models}
\label{app:etta_policy_optimization_details}

This section specifies the DiffusionNFT~\citep{zheng2026diffusionnft} objective used in Section~\ref{sec:policy_optimization_diffusion}. The OOD diffusion model~\citep{lee2025etta} generates continuous latents with a diffusion transformer and decodes them through an audio autoencoder. Optimization acts on completed latent generations; Appendix~\ref{app:etta_training_config} gives the rollout and training settings.

\subsubsection{Preference Weights and Forward Noising}

\paragraph{Preference weights.}
For each caption, we generate $G$ clean latent candidates, decode them to waveforms, and convert the audio to 16-kHz mono for judging. After computing the rewards in Equation~\eqref{eq:policy_candidate_reward} and retaining groups with sufficient reward variation, we use the statistics in Equation~\eqref{eq:app_group_reward_statistics} to obtain
\begin{equation}
    \begin{aligned}
        A_{c,i}^{\mathrm{NFT}}
        &= \operatorname{clip}\left(\frac{r_{c,i}-\mu_c}{\sigma_c},-A_{\max},A_{\max}\right), \\
        w_{c,i}&=\frac{1}{2}+\frac{A_{c,i}^{\mathrm{NFT}}}{2A_{\max}}\in[0,1],
    \end{aligned}
\end{equation}
where $A_{\max}>0$ bounds the standardized advantage. The $w_{c,i}$ are optimizer-specific preference weights, not a redefinition of the shared rewards $r_{c,i}\in[-1,1]$, and remain fixed during the update.

\paragraph{Forward noising.}
For each generated clean latent $\mathbf z_0$, we independently draw $t\sim p_{\mathrm{time}}$ on $(0,1)$ and Gaussian noise $\boldsymbol\epsilon$, then construct
\begin{equation}
    \mathbf z_t=(1-t)\mathbf z_0+t\boldsymbol\epsilon,
    \qquad \boldsymbol\epsilon\sim\mathcal N(\mathbf 0,\mathbf I).
\end{equation}
Here, $p_{\mathrm{time}}$ is the noise-time distribution after the configured timestep shift. We draw fresh noise--time pairs while holding generated latents fixed. No gradients pass through sampling, and no sampling trajectories or their likelihoods are required.

\subsubsection{Negative-Aware Flow-Matching Objective}

\paragraph{Guided predictions.}
Let $\mathbf v_\theta(\mathbf z_t,t,c)$ and $\mathbf v_\theta(\mathbf z_t,t,\varnothing)$ be the conditional and null-text velocity predictions. We use
\begin{equation}
    \mathbf v^{\mathrm{cfg}}_\theta(\mathbf z_t,t,c)
    ={}\mathbf v_\theta(\mathbf z_t,t,\varnothing) + \gamma_{\mathrm D}\left[\mathbf v_\theta(\mathbf z_t,t,c)
    -\mathbf v_\theta(\mathbf z_t,t,\varnothing)\right]
\end{equation}
with the same $\gamma_{\mathrm D}$ for sampling, training, and the frozen reference model.

\paragraph{Positive and negative branches.}
For $\beta=1$ and one update per rollout batch, write $\mathbf u_\theta=\mathbf v^{\mathrm{cfg}}_\theta(\mathbf z_t,t,c)$ and define
\begin{equation}
    \mathbf u_{\mathrm{old}}=\operatorname{sg}(\mathbf u_\theta),
    \qquad \mathbf u^+_\theta=\mathbf u_\theta,
    \qquad \mathbf u^-_\theta=2\mathbf u_{\mathrm{old}}-\mathbf u_\theta.
\end{equation}
The branches have identical forward values before the update but opposite derivatives with respect to the current prediction. This single-update setting does not require a separate old-policy model. For a velocity prediction $\mathbf u$, the clean-latent estimate and adaptively normalized reconstruction loss are
\begin{equation}
    \begin{aligned}
        \widehat{\mathbf z}_0(\mathbf u)&=\mathbf z_t-t\mathbf u, \\
        \ell(\mathbf u)
        &=\frac{\operatorname{MSE}\left(\widehat{\mathbf z}_0(\mathbf u),\mathbf z_0\right)}
        {\operatorname{sg}\left(\max\left\{
        \operatorname{MAE}\left(\widehat{\mathbf z}_0(\mathbf u),\mathbf z_0\right),\delta
        \right\}\right)}.
    \end{aligned}
\end{equation}
MSE and MAE average squared and absolute errors over latent elements. Each branch has its own detached normalization factor, with $\delta>0$ ensuring numerical stability.

\paragraph{Preference optimization and reference regularization.}
With $\mathbf u_{\mathrm{ref}}=\mathbf v^{\mathrm{cfg}}_{\mathrm{ref}}(\mathbf z_t,t,c)$ from the frozen initial checkpoint, we minimize
\begin{equation}
    \mathcal L_{\mathrm{Diffusion}}(\theta)=\mathbb E\Big[
    \alpha_{\mathrm{NFT}}\big\{w_{c,i}\ell(\mathbf u^+_\theta)
    +(1-w_{c,i})\ell(\mathbf u^-_\theta)\big\} + \lambda_{\mathrm{ref}}\operatorname{MSE}(\mathbf u_\theta,\mathbf u_{\mathrm{ref}})
    \Big].
\end{equation}
The expectation covers retained candidates and fresh noise--time draws; $\alpha_{\mathrm{NFT}}>0$ scales only the NFT term. Before the update, the opposite branch derivatives multiply the reconstruction gradient by $\alpha_{\mathrm{NFT}}(2w_{c,i}-1)=\alpha_{\mathrm{NFT}}A_{c,i}^{\mathrm{NFT}}/A_{\max}$. Above-average candidates promote reconstruction, below-average candidates act in the opposite direction, and zero advantage yields no NFT gradient. The reference penalty constrains guided velocity at the same noised latent, time, and caption; it is not an evaluated KL divergence between generation distributions. Each batch receives one update before fresh rollouts are generated.

\section{Training Configurations}
\label{app:training_config}

This appendix summarizes the training configurations for \model and reward-guided optimization of Audex and the OOD Diffusion model. We report data sampling, optimization hyperparameters, and computational settings.

\subsection{Reward Model Training}
\label{app:judge_training_config}

Table~\ref{tab:judge_training_config} summarizes the Stage-II data sampling coefficients and the training settings for both stages. For Holistic Preference, Fine-grained Alignment, and Perceptual Quality, the reported sample counts include both candidate orderings obtained by reversing each comparison pair, and are therefore twice the original numbers of comparison examples.

\begin{table}[tbhp]
\centering
\caption{Reward-model data sampling (upper) and training configurations (lower).}
\label{tab:judge_training_config}
\small
\setlength{\tabcolsep}{4pt}
\renewcommand{\arraystretch}{1.08}

\begin{tabular*}{\linewidth}{@{\extracolsep{\fill}}lcc@{}}
\toprule
\textbf{Training component}
& \textbf{Stage-II coefficient}
& \textbf{Weighted training samples} \\
\midrule
Holistic Preference & $1.0$ & 326,654 \\
Fine-grained Alignment & $1.0$ & 130,304 \\
Perceptual Quality & $0.2$ & 23,696 \\

\addlinespace[4pt]
\hdashline
\addlinespace[4pt]

Audio Flamingo 3 understanding data & $0.002$ & 9,470 \\
Music Flamingo understanding data & $0.02$ & 218,130 \\
Music-theory question answering & $0.5$ & 7,436 \\
General text instruction data & $0.01$ & 11,096  \\
\end{tabular*}

\begin{tabular*}{\linewidth}{@{\extracolsep{\fill}}lcc@{}}
\toprule
\textbf{Setting} & \textbf{Stage I} & \textbf{Stage II} \\
\midrule
Optimizer & Adam & Adam \\
Adam $(\beta_1,\beta_2)$ & $(0.9,0.999)$ & $(0.9,0.999)$ \\
Peak learning rate & $2\times10^{-5}$ & $2\times10^{-5}$ \\
Minimum learning rate (configured) & $10^{-6}$ & -- \\
Learning-rate schedule & Cosine & Constant after warmup \\
Warmup & $2.5\%$ of samples & $50$ steps \\
Weight decay & $0.05$ & $0.05$ \\
Gradient-norm clipping & $1.0$ & $1.0$ \\
Hidden / attention dropout & $0.0 / 0.0$ & $0.0 / 0.0$ \\
Training precision & BF16 & BF16 \\
Global batch size & $128$ & $128$ \\
Microbatch size per GPU & $1$ & $1$ \\
Maximum packed sequence length & $131{,}072$ & $131{,}072$ \\
Packing-buffer size & $8{,}192$ & $8{,}192$ \\
\midrule
Number of GPUs & \multicolumn{2}{c}{$128$} \\
Tensor / pipeline / context parallelism & \multicolumn{2}{c}{$4 / 1 / 1$} \\
Data-parallel degree & \multicolumn{2}{c}{$32$} \\
Gradient-accumulation steps & \multicolumn{2}{c}{$4$} \\
\bottomrule
\end{tabular*}

\par
\parbox{\linewidth}{\footnotesize
After weighting, the non-tie-to-tie ratio was $10{:}1$. Batch sizes and sequence lengths refer to packed multimodal sequences.}
\end{table}

\paragraph{Implementation.}
Both stages use Megatron-LM~\citep{shoeybi2019megatron} with Transformer Engine, BF16 training, a distributed optimizer, and Energon sequence packing. The dataloader mixes datasets using nested epoch-based repetition coefficients and packs variable-length examples with a balanced greedy knapsack procedure. The batch sizes and sequence lengths in Table~\ref{tab:judge_training_config} therefore refer to packed multimodal sequences rather than individual comparisons. Training runs on $16$ eight-GPU nodes with sequence parallelism and selective MLP activation recomputation.

Stage II is initialized from the Stage-I checkpoint at step $13{,}469$, reusing its tokenizer. We fine-tune the full language model and audio projection adapter while keeping the audio encoder frozen, as specified in Appendix~\ref{app:judge_backbone}. For pairwise examples, autoregressive cross-entropy is applied only to the assistant's final decision response, with all caption, instruction, and audio-input positions masked; capability-retention examples use their original textual response targets. The learning rate increases to $2\times10^{-5}$ over $50$ warmup steps and remains constant thereafter, with the remaining optimization settings reported in Table~\ref{tab:judge_training_config}. Checkpoints are saved every $200$ steps and evaluated offline. We use the checkpoint at step $400$ as the frozen judge for downstream policy optimization.

\subsection{Audex Policy Optimization}
\label{app:ar_training_config}

\paragraph{Rollout collection and batching.}
We implement CFG-aware GSPO for Audex-2B and Audex-30B-A3B using NeMo RL~\citep{nemo-rl}, with FSDP2 policy training and colocated vLLM rollout generation. Table~\ref{tab:policy_training_config} summarizes their configurations alongside the diffusion model. The frozen judge compares all candidate pairs within each caption group in both orders. For Audex-2B, each update uses $16$ retained caption groups with $G=16$ candidates per caption, giving a global batch of $256$ generated sequences. Groups with reward standard deviation at most $0.05$ are discarded, and additional groups are collected until the training batch is filled, with a limit of ten generation batches. Audex-30B-A3B instead collects $48$ captions with $G=8$ candidates each, giving a global batch of $384$, without dynamic group filtering or resampling. Both models use one optimizer update per collected training batch before synchronizing the updated parameters to the rollout engine.

\begin{table}[tbhp]
\centering
\caption{Policy-optimization configurations for Audex and OOD Diffusion models. Rollout counts are reported before group filtering; algorithm-specific parameters are given in the corresponding text.}
\label{tab:policy_training_config}
\small
\setlength{\tabcolsep}{4pt}
\renewcommand{\arraystretch}{1.08}
\begin{tabular*}{\linewidth}{@{\extracolsep{\fill}}lccc@{}}
\toprule
\textbf{Setting} & \textbf{Audex-2B} & \textbf{Audex-30B-A3B} & \textbf{OOD Diffusion Model} \\
\midrule
\multicolumn{4}{@{}l}{\textit{Data and rollout collection}} \\
Candidates per caption $G$ & $16$ & $8$ & $16$ \\
Captions per collection & $16$ & $48$ & $12$ \\
Candidates per collection & $256$ & $384$ & $192$ \\
Group-retention condition & $\sigma_c>0.05$ & No filtering & $\sigma_c\geq0.05$ \\
CFG scale (rollout / training) & $3.0 / 3.0$ & $3.0 / 3.0$ & $3.5 / 3.5$ \\
\midrule
\multicolumn{4}{@{}l}{\textit{Optimization}} \\
Objective & GSPO & GSPO & DiffusionNFT \\
Optimizer & \multicolumn{3}{c}{AdamW}\\
Learning rate & $3\times10^{-6}$ & $3\times10^{-6}$ & $5\times10^{-6}$ \\
Learning-rate schedule & \multicolumn{2}{c}{Constant after warmup} & -- \\
Warmup steps & \multicolumn{2}{c}{$10$} & -- \\
Gradient-norm clipping & \multicolumn{3}{c}{$1.0$} \\
Updates per collected training batch & \multicolumn{3}{c}{$1$} \\
\midrule
\multicolumn{4}{@{}l}{\textit{Compute and checkpoints}} \\
Policy precision (train / rollout) & FP32 / FP32 & BF16 / BF16 & FP32 / FP32 \\
Policy / judge GPUs & $16 / 16$ & $48 / 16$ & $6 / 2$ \\
Judge precision & BF16 & BF16 & BF16 \\
Judge batch size per replica & $16$ & $16$ & $16$ \\
\bottomrule
\end{tabular*}
\par
\parbox{\linewidth}{\footnotesize Audex-2B resamples to obtain $256$ retained candidates per update; Audex-30B-A3B uses all $384$ candidates. Diffusion model's $192$ candidates are counted before filtering and do not denote a fixed post-filtering optimization batch.}
\end{table}

\paragraph{Guidance and codec constraints.}
Both Audex models use CFG scale $\gamma=3.0$ and temperature $\tau=1.0$ for rollout generation and policy-likelihood evaluation, without top-$k$ or top-$p$ truncation. XCodec1 uses four interleaved codebooks at $50$ frames per second. We cap generation at $2{,}000$ codec tokens, corresponding to ten seconds, followed by the audio-generation end token; earlier termination is allowed at complete-frame boundaries. The same codebook-phase mask is applied during rollout generation and likelihood evaluation, so sampling uses the full softmax over the codec-valid support. The current model supplies the null branch, while the frozen SFT initialization supplies the reference policy.

\paragraph{Optimization and compute.}
Both models use a reward standard-deviation floor $\sigma_{\mathrm{floor}}=0.1$, GSPO clipping widths $(\epsilon_-,\epsilon_+)=(3\times10^{-4},4\times10^{-4})$, and fixed regularization coefficients $\lambda_{\mathrm{cfg}}=0.005$ and $\lambda_{\varnothing}=0.1$. The regularizer input and output caps are $(d_{\max},k_{\max})=(20,10)$. Training uses a microbatch size of one per GPU and a maximum total sequence length of $2{,}560$. For Audex-30B-A3B, the ten-step linear warmup increases the learning rate from $0.1$ times its configured value to the full value, followed by a constant schedule.

Audex-2B uses $16$ policy GPUs and $16$ judge GPUs across four nodes, with FP32 policy training and rollout generation. Audex-30B-A3B uses $48$ policy GPUs and $16$ judge GPUs across eight nodes, with BF16 policy computation and rollout generation while retaining FP32 master weights and optimizer states. Training uses tensor-parallel degree one for both models; rollout generation uses degrees one and two for Audex-2B and Audex-30B-A3B, respectively. The 30B run enables activation checkpointing and accumulates null-regularizer gradients through a separate backward pass before the same optimizer step to limit peak memory. Training and generation share the policy GPUs by alternating execution.

\subsection{Diffusion Model Policy Optimization}
\label{app:etta_training_config}

\paragraph{Rollouts and preference updates.}
We fine-tune our OOD Diffusion model's full generative backbone using DiffusionNFT, keeping \model and the initial diffusion model (i.e., the reference model) frozen. Rollouts use $40$-step DPM++ sampling~\citep{lu2025dpm} with CFG scale $\gamma_D=3.5$; the same guidance scale is used for current and reference velocity predictions during training. We retain caption groups with reward standard deviation at least $0.05$, clip standardized advantages to $[-5,5]$, and map them to preference weights in $[0,1]$. For each retained candidate, the update uses eight independently sampled noise--time pairs. Noise times are drawn uniformly before the configured timestep shift, and the generated clean latents remain fixed during optimization.

\paragraph{Optimization and compute.}
The NFT objective uses $\beta=1$ and loss multiplier $\alpha_{\mathrm{NFT}}=5$, with reference-velocity regularization coefficient $\lambda_{\mathrm{ref}}=0.01$. We take one optimizer step per collected batch and then generate fresh candidates. The shared configuration fields are reported in Table~\ref{tab:policy_training_config}. Training uses one eight-GPU node, with six training ranks and two BF16 judge replicas. Each rank collects two captions with $16$ candidates each, yielding $12$ caption groups and $192$ candidates before filtering; the eight noise--time draws per retained candidate do not count as additional generated candidates. Reward-based early stopping is disabled, and checkpoints are evaluated offline.

\section{Evaluation Protocols}

\subsection{Music Evaluators}
\label{app:music_evaluators}

The six pointwise baselines in Section~\ref{sec:judge_evaluation} use scores from four pointwise music evaluators. Each evaluator scores one candidate at a time.

\begin{itemize}[
    leftmargin=1.3em,
    labelsep=0.45em,
    topsep=2pt,
    itemsep=2pt,
    parsep=0pt,
    partopsep=0pt
]
\item \textbf{Audiobox Aesthetics}~\citep{tjandra2025meta}.
We use \emph{Content Enjoyment} (CE) and \emph{Production Quality} (PQ) as separate scoring signals. CE estimates subjective listening appeal; PQ assesses technical quality, including clarity, fidelity, dynamics, and spatial presentation. Both predictors take only the waveform as input and are trained on human ratings on a 1--10 scale.

\item \textbf{CMI-RM}~\citep{ma2026cmi}.
Given a clip and its conditioning inputs, CMI-RM predicts two scores: \emph{Musicality}, which assesses musical and production quality, and \emph{Alignment}, which measures adherence to the caption. We use the two scores separately.

\item \textbf{MuQ-MuLan}~\citep{zhu2025muq}.
This contrastively trained music--text embedding model scores the similarity between a clip and its caption. We report this score as \emph{MuQ}.

\item \textbf{TuneJury}~\citep{kim2026tunejury}.
TuneJury uses pretrained audio and text representations with a learned scoring head to predict a single preference score for each caption--audio pair. Like CMI-RM, it is trained with pairwise preference supervision but scores candidates individually at inference.
\end{itemize}

\subsection{Overall Preference Annotation}
\label{app:overall_preference_annotation}

For the overall-preference evaluation in Section~\ref{sec:judge_evaluation}, we recruit 50 participants through \textit{Prolific}. Each candidate pair is evaluated by at least two participants, who listen to both clips in full before responding.

\begin{figure}[htb]
\centering
\includegraphics[
    width=0.95\linewidth,
    trim={1cm 15cm 1cm 1cm},clip
]{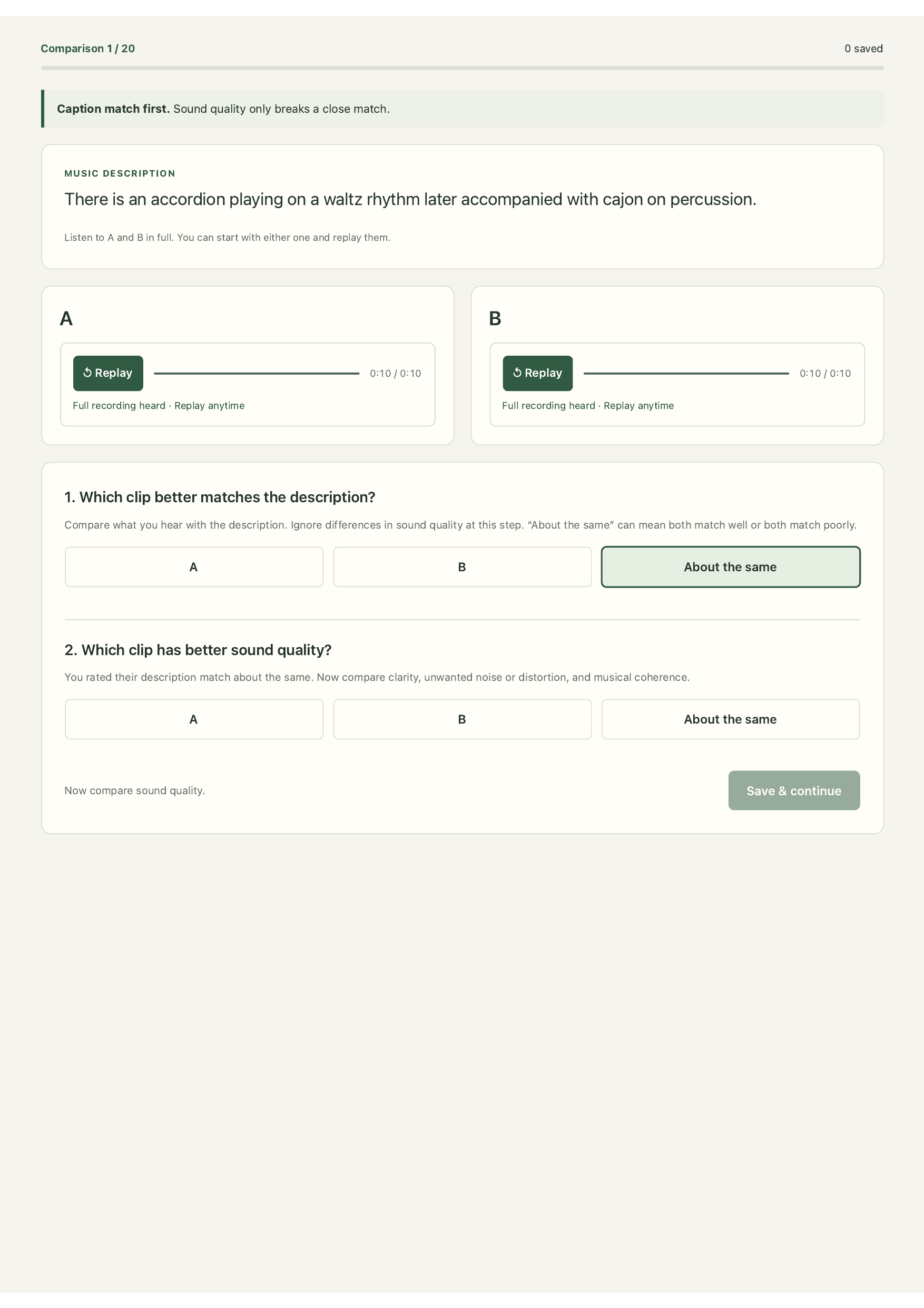}
\caption{User Interface for Overall Preference Annotation. Sound-quality comparison shown only after participants select ``About the same'' for caption alignment.}
\label{fig:overall_preference_annotation}
\end{figure}

Overall preference follows a two-stage rule: caption alignment takes priority, and sound quality is used only to break alignment ties. Participants first compare how well the two clips match the caption, ignoring differences in sound quality. If they choose A or B, that choice is recorded as the overall preference, and they proceed to the next pair. Only when they select ``About the same'' are they asked to compare sound quality. The second-stage response determines the final preference, with ``About the same'' recorded as a Tie. Figure~\ref{fig:overall_preference_annotation} shows the second-stage interface.

We retain only candidate pairs for which all annotators agree on the final preference (\emph{A}, \emph{B}, or \tielabel{}).

\subsection{Automatic Evaluation}

We report five automatic generation metrics: Audiobox Aesthetics CE and PQ, CMI-RM Musicality and Alignment, and MuQ-MuLan similarity (Appendix~\ref{app:music_evaluators}). Each sample is scored independently, with the conditioning caption supplied when required.

\subsection{Human Evaluation}

We evaluate individual samples for overall quality (OVL) and caption relevance (REL), each on a five-point scale. Higher scores indicate better quality for OVL and a closer caption match for REL.

\begin{figure}[htb]
\centering
\includegraphics[
    width=0.95\linewidth,
    trim={3.5cm 21.5cm 3.5cm 4cm},clip
]{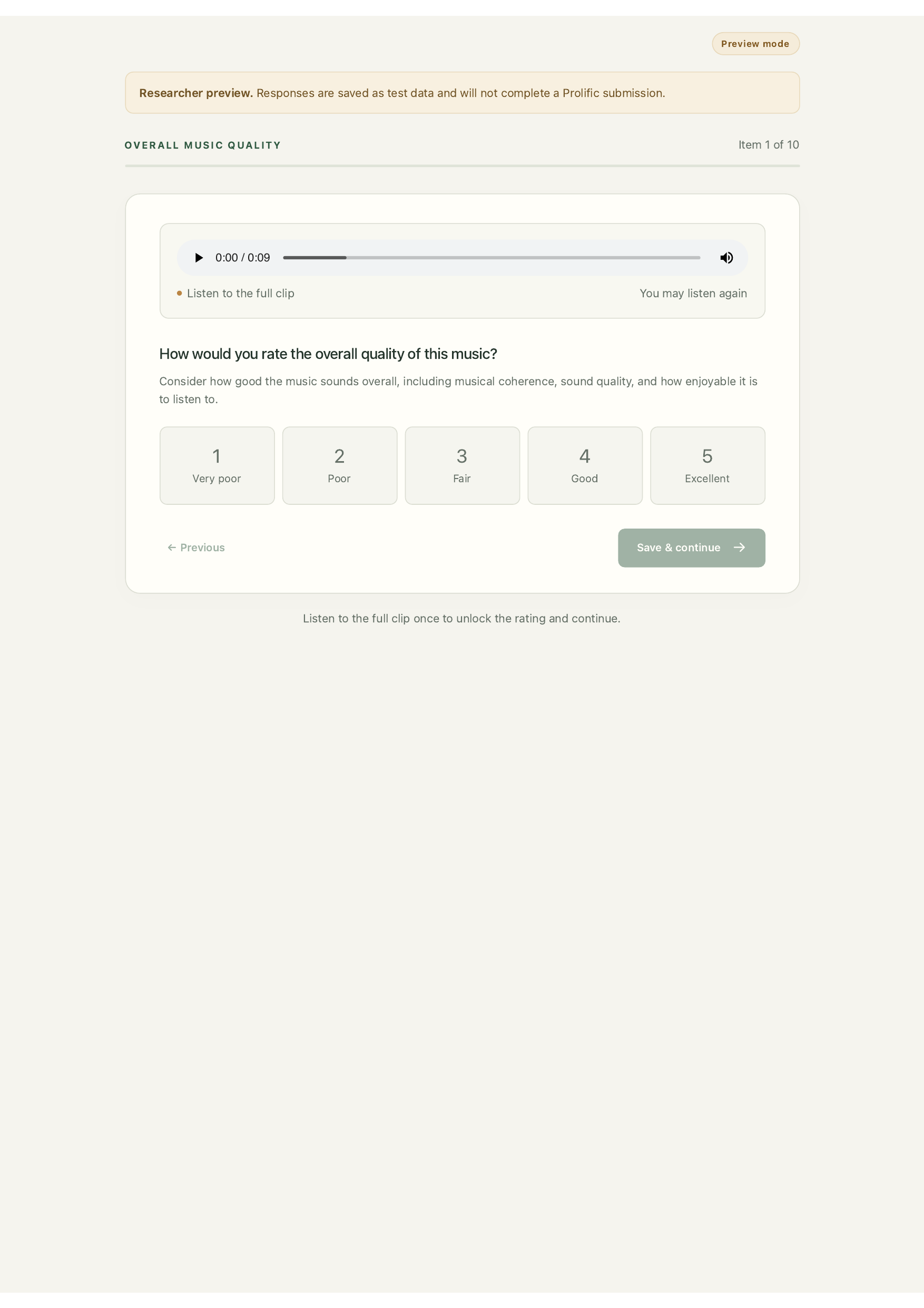}
\caption{Human evaluation interface for overall quality (OVL).}
\label{fig:metric_OVL}
\end{figure}

\paragraph{Overall quality (OVL).}
Participants rate the overall listening quality of each sample without seeing its caption. Figure~\ref{fig:metric_OVL} shows the evaluation interface.

\begin{figure}[htb]
\centering
\includegraphics[
    width=0.95\linewidth,
    trim={3.5cm 11.5cm 3.5cm 4cm},clip
]{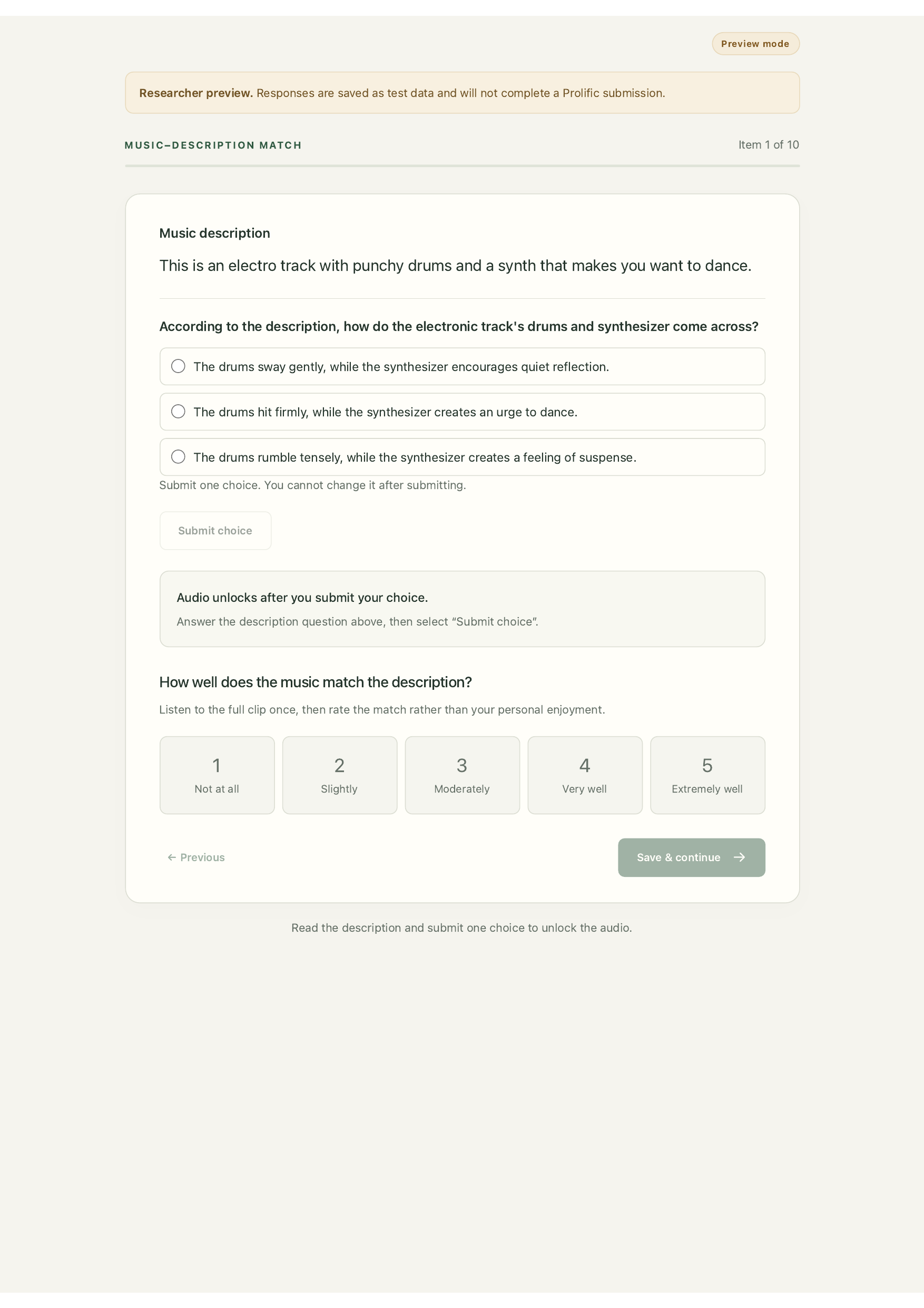}
\caption{Human evaluation interface for caption relevance (REL).}
\label{fig:metric_REL}
\end{figure}

\paragraph{Caption relevance (REL).}
Participants see the caption and rate how well the music matches the description. Figure~\ref{fig:metric_REL} shows the evaluation interface.

\paragraph{Study setup.}
We recruit 50 participants through \textit{Prolific} for this study. Recruitment is separate from that for the overall-preference annotation study (Appendix~\ref{app:overall_preference_annotation}). We evaluate 150 samples from each system, with each sample receiving 10 independent OVL ratings and 10 independent REL ratings. For each metric, we first average the ratings for each sample, then average the resulting sample-level scores for each system.
\section{Related Work}

\paragraph{Music evaluation and preference supervision.}
Existing music evaluators capture different aspects of generation: MuQ-MuLan measures music--text similarity, Audiobox Aesthetics predicts audio quality and listening appeal, and CMI-RM and TuneJury provide learned evaluation scores~\citep{zhu2025muq,tjandra2025meta,ma2026cmi,kim2026tunejury}. These methods evaluate each candidate independently at inference, whereas \model{} jointly compares two clips under an explicit alignment-first, quality-second criterion. Controlled degradations have also been used to examine whether audio evaluation metrics follow expected quality orderings, including FAD~\citep{kilgour2018fr} and MAD~\citep{huang2025aligning}. We adapt this principle to construct same-source quality preferences, complementing holistic judgments and fine-grained alignment supervision.

\paragraph{Pairwise preferences and reward aggregation.}
Bradley--Terry models represent preferences through differences between scalar utilities~\citep{bradley1952rank}. Nash Learning from Human Feedback instead learns a joint preference model to guide policy optimization~\citep{munos2023nash}, while Self-Play Preference Optimization constructs rewards from comparisons against policy-sampled opponents~\citep{swamy2024minimaximalist}.

\paragraph{Reward-guided music generation.}
MusicRL explores reinforcement learning with task-specific rewards and human preferences for autoregressive music generation~\citep{cideron2024musicrl}, while DRAGON studies reward optimization for music diffusion models using instance-level and distributional signals~\citep{bai2025dragon}. Our work investigates direct pairwise music judgment as a shared reward interface across generator architectures. Optimizing imperfect reward proxies can produce reward overoptimization~\citep{gao2023scaling}; music-specific concerns include exploiting loudness sensitivity in evaluation models~\citep{bai2025dragon}. These findings motivate assessing reward utility through both automatic metrics and human ratings. Direct pairwise comparison does not by itself guarantee robustness to reward exploitation.

\clearpage
\setcitestyle{numbers}
\bibliographystyle{plainnat}
\bibliography{paper}

\end{document}